\documentclass[conference]{IEEEtran}

\usepackage[sort]{cite}
\usepackage{xspace}
\usepackage[draft,inline,nomargin,index]{fixme} %
\fxsetup{theme=color,mode=multiuser}

\usepackage{kotex}
\usepackage{subcaption}
\usepackage{soul}

\usepackage{colortbl}

\usepackage[
draft=false,
breaklinks,
colorlinks,
pdfpagelabels=false,
linkcolor=blue!50!black,
citecolor=blue!50!black,
filecolor=blue!50!black,
urlcolor=blue!50!black
]{hyperref}

\usepackage{enumitem}
\usepackage{graphicx}
\usepackage{threeparttable}
\usepackage{multirow}
\usepackage{makecell}
\usepackage{booktabs}
\usepackage{diagbox}
\usepackage{tikz}

\usepackage{fancyvrb}
\usepackage{amsmath}
\usepackage{amssymb}
\usepackage{adjustbox}
\usepackage{array}
\usepackage{tabularx}
\newcolumntype{Y}{>{\centering\arraybackslash}X}
\usepackage{xparse}
\NewDocumentCommand{\rot}{O{45} O{1em} m}{\makebox[#2][l]{\rotatebox{#1}{#3}}}%

\usepackage{graphicx}

\usepackage{tabularray}
\usepackage{shortcuts}
\definecolor{editorBlue}{RGB}{1, 34, 116}
\definecolor{editorGray}{rgb}{1, 1, 1}

\newcommand{\eg}{\textit{e.g., }}
\newcommand{\ie}{\textit{i.e., }}

\PassOptionsToPackage{expansion=false}{microtype}

\usepackage{hyperref}

\begin{document}

\title{\sys: Identifying JavaScript Trackers via Interaction Simulation and
Dynamic Taint Tracking}

\author{
\IEEEauthorblockN{Jaeho Bae}
\IEEEauthorblockA{UNIST\\
bjho@unist.ac.kr}
\and
\IEEEauthorblockN{Chaeyoung Moon}
\IEEEauthorblockA{UNIST\\
mcy325@unist.ac.kr}
\and
\IEEEauthorblockN{Yuseok Jeon}
\IEEEauthorblockA{Korea University\\
ys\_jeon@korea.ac.kr}
\and
\IEEEauthorblockN{Seongil Wi}
\IEEEauthorblockA{UNIST\\
seongil.wi@unist.ac.kr}
}

\maketitle

\begin{abstract}
    Modern websites commonly embed advertising and tracking service (ATS)
    JavaScript files, raising privacy concerns. To address this problem, prior
    work has proposed machine learning-based approaches that model and
    classify common ATS script behaviors.
    However, these approaches have largely overlooked ATS scripts that are
    dynamically loaded in response to user interactions, leading to performance
    degradation.
    We attribute this degradation to \frag that are prevalent
    among interaction-triggered scripts, in which multiple JS files collaborate
    to carry out tracking.

    In this paper, we present \sys, an ATS analysis framework that combines
    user interaction simulation with \dtt to identify ATS scripts hidden behind
    those interactions.
    To enable this capability, we propose two data-driven techniques for
    interaction scheduling and taint source identification that minimize the
    search space while improving detection accuracy.
    \sys achieves \adttAcc\% accuracy on scripts collected from 2K websites and
    maintains consistent detection performance on interaction-triggered
    scripts. In contrast, existing tools exhibit an 11.87\% drop in recall on
    these scripts.
    Notably, user interactions expose \interactionLoadedATSRate$\times$ as many
    ATS scripts as the initial page load does.
    Our analysis further shows that \fragmentedInteractionRate\% of
    interaction-triggered ATS scripts are fragmented.
    Finally, in a large-scale analysis of 1.27M websites, \sys uncovers
    \totalATS ATS scripts, including \totalMissed scripts missed by existing filter
    lists. We reported the corresponding URLs to filter-list maintainers,
    \incorporatedATS of which have since been incorporated into their lists.

\end{abstract}

\section{Introduction} \label{s:intro}

Modern websites extensively embed third-party advertising and tracking service
(ATS) resources to support advertising, analytics, and user-activity
monitoring.
These resources frequently collect browsing histories, identifiers, and
interaction data, raising significant privacy risks, such as reconstructing
users' browsing histories or harvesting device
identifiers~\cite{mayer:2012:oakland, englehardt:2015:oldwww,
gugelmann:popets:2015, razaghpanah:2018:ndss}.
To counter such practices, over 912 million users employ ATS blocking
tools~\cite{statistics}, such as Adblock Plus~\cite{adblockplus} and uBlock
Origin~\cite{ublockorigin}, thereby improving user privacy and browsing
performance.

Recently, numerous machine learning (ML)-based ATS blocking techniques have
been proposed~\cite{iqbal:sp:2020, siby:usenixsec:2022, lee:www:2024,
lee:ccs:2023, amjad:ccs:2024}. These methods commonly model the ATS behaviors
crawled in the \textit{initial loading context} of ATS resources. In
particular, they capture relationships among DOM elements, JavaScript (JS)
code, and network requests created during the initial page load, and train
classifiers on these representations to detect ATS resources.

However, these existing approaches share a critical limitation: they focus only
on the initial page load and therefore miss ATS behaviors triggered by
\textit{user interactions} (\eg clicking and scrolling).
Such interaction-triggered behaviors are commonly carried out by
\textit{\frag}, where multiple JS files are dynamically loaded across a series
of interactions and jointly collect, process, and exfiltrate user data.

AdGraph~\cite{iqbal:sp:2020}, WebGraph~\cite{siby:usenixsec:2022}, and
AdFlush~\cite{lee:www:2024} learn relationships among web elements (\eg DOM,
JS, and network) only during the initial loading context, and therefore fail to
classify ATS scripts executed in unseen contexts triggered by diverse
interactions.
AdCPG~\cite{lee:ccs:2023} learns the syntax and semantics of the individual ATS
script files fetched during the initial page load but fails to capture complex
inter-file interactions among \frag.

Notably, within a single page, the number of interaction-triggered ATS scripts
is about \interactionLoadedATSRate$\times$ that of the initial page load.
This highlights that many ATS scripts are activated by user actions such
as clicking ads, engaging with banners, or scrolling to dynamically track user
information.
These findings show that fragmenting ATS behaviors and hiding them behind
interactions serves as an effective evasion strategy against existing blocking
tools.

\noindent\textbf{Contributions.}
We propose \sys, an ATS detection framework that concretely identifies unknown
ATS scripts, including fragmented ones.
The core idea of \sys is to leverage browser-level \dtt combined with user interaction
simulations.
Even when ATS scripts are fragmented and hidden behind user interactions, \sys
detects them by dynamically tracking privacy-sensitive data flows while
simulating appropriate user interactions.

Leveraging \dtt to detect ATS scripts entails two technical challenges.
(1) Simulating all combinations of user interactions is infeasible for
efficient detection.
(2) ATS scripts rely on diverse APIs, making it difficult to construct a
complete and precise list of taint sources.

To address the interaction selection problem, we prioritize user interactions
that primarily influence JS loading. We assign probability scores to individual
interactions and their combinations according to their respective JS loading
frequencies and use these scores to schedule interactions, thereby reducing
the search space.
To address the source identification problem, we use an ML-based approach to
automatically derive taint sources. In particular, we train a random forest
classifier to distinguish ATS flows from non-ATS flows. We then calculate
feature importance scores to estimate each API's contribution to this
classification.
Through this process, we identify \ourSource taint sources that are strongly
associated with ATS behaviors.

We evaluated the performance of \sys against state-of-the-art ATS detection
tools on the 2K websites. \sys achieved an accuracy of \adttAcc\%,
outperforming AdGraph, WebGraph, AdFlush, AdCPG, and NoT.js.
For interaction-triggered ATS scripts, \sys achieved 95.67\% recall,
maintaining performance consistent with the initial loading context, whereas
existing tools suffered an average recall drop of 11.87\%.

Interestingly, \fragmentedInteractionRate\% of interaction-triggered ATS
scripts were fragmented, indicating a strong association between user interactions
and fragmentation.
We further analyzed diverse collaboration patterns among fragmented scripts
across different source-sink categories on the Tranco top-12K websites. In
particular, we observed that two to eight \frag often worked together to carry
out a single ATS behavior.
Our analysis also reveals that 26.74\% of detected ATS flows rely on implicit
flows, where taint sources influence sinks through control-flow dependencies
rather than direct data propagation. This shows that implicit flows play a
substantial role in privacy-related behaviors, particularly ATS behaviors.

In a large-scale evaluation on the top-12K websites and \emergingWebsites
emerging websites (\ie websites first observed through newly issued
TLS certificates on CertStream~\cite{certstream}), \sys identified \totalATS
ATS scripts.
Among them, \totalMissed scripts were collectively missed by eight representative filter
lists~\cite{elist,eprivacy,peterlow,fansocial,warning,uprivacy,adtrack,foy}.
We reported these unknown ATS scripts to filter-list forums.
At the time of writing, maintainers have responded to \numResponse reports,
while the remaining reports are still awaiting review.
Of the reviewed reports, \incorporatedATS script URLs have been incorporated
into the filter lists, demonstrating \sys's practical utility in supporting
filter-list maintenance.

Our key contributions are summarized as follows:
\begin{enumerate}[leftmargin=0.5em, itemindent=2.5em]

    \item[1.] We shed light on a prevalent evasion strategy against ATS blocking
        tools: fragmented ATS scripts loaded through dynamic user interactions.

    \item[2.] We propose \sys, the first approach that combines \dtt with user
        interactions for ATS classification.

     \item[3.] We demonstrate the superior performance of \sys over
         state-of-the-art ATS blocking tools on the 2K websites in offline discovery.

    \item[4.] We identify \totalATS ATS scripts from 1.27M websites.
        Existing filter lists missed \totalMissed of them, and our reports led
        to the incorporation of \incorporatedATS of these missed scripts into
        the lists.

\end{enumerate}

\section{Background} \label{s:background}

\subsection{Dynamic Taint Tracking} \label{ss:dtt}

Dynamic taint tracking (DTT)~\cite{schwartz:2010:oakland, clause:2007:issta} is
a technique for monitoring the data flow of sensitive and untrusted information
during runtime.
It has been widely used in privacy analyses to prevent confidential data from
leaking into public outputs~\cite{egele:2007:usenix, li:ccsac:2021,
enck:2010:osdi, sun:2016:ccs, chen:2018:ccs}, and in security analyses to
detect malware or vulnerabilities~\cite{newsome:2005:ndss, lekies:2013:ccs,
melicher:2018:ndss,melicher:2021:www, she:2020:oakland, klein:2022:esp}.

DTT monitors data flows from taint \textit{sources} to sensitive \textit{sinks}
at runtime.
It begins at predefined taint sources, which are APIs that emit relevant data.
The set of taint sources varies with the analysis context: in security
analyses, sources may include attacker-controlled inputs~\cite{lekies:2013:ccs,
melicher:2018:ndss}, while in privacy analyses, sources typically involve
user-sensitive information~\cite{li:ccsac:2021, boussaha:popets:2024}.
Data from these sources is labeled and tracked as it propagates at runtime.
A taint event is reported when labeled data reaches a sensitive sink, \ie a
security-critical API such as one that transmits information to a third-party server.
We refer to such a monitored source-to-sink data flow as a \textit{flow}.

\subsection{ATS Blocking} \label{ss:ats}

Advertising and tracking services (ATS) enable personalized user experiences,
but they also introduce significant privacy and usability
concerns~\cite{mayer:2012:oakland, merzdovnik:2017:esp, englehardt:2015:oldwww,
razaghpanah:2018:ndss,dambra:2022:usenixsec, shin:2024:acsac}.
Notably, 81\% of all ATS-related requests are triggered by
JavaScript (JS)~\cite{amjad:2023}.
The \texttt{standalone\_ats.js} script in Figure~\ref{fig:motivative}
    illustrates an example of an ATS script. It collects sensitive user
    information such as browser information (\texttt{userAgent}) and screen
information (\texttt{availLeft}) in
Lines~\hyperref[fig:motivative]{2}--\hyperref[fig:motivative]{5}.
All of this data is stored in
\texttt{rumData}~(Line~\hyperref[fig:motivative]{1}) and then transmitted to an
external server via \texttt{sendBeacon}
(Line~\hyperref[fig:motivative]{7}).

To mitigate these issues, existing tools such as Adblock Plus~\cite{adblockplus} and
uBlock Origin~\cite{ublockorigin} block ATS resources using manually curated
URL filter lists~\cite{snyder:2020:pomacs}. However, such manual approaches
lack scalability and suffer from evasion by altering the resource's
URL~\cite{chen:2021:oakland, lin:2022:www, iqbal:imc:2017}.

Recently, ML-based ATS blocking methods such as AdGraph~\cite{iqbal:sp:2020},
WebGraph~\cite{siby:usenixsec:2022},
AdFlush~\cite{lee:www:2024}, AdCPG~\cite{lee:ccs:2023}, and
NoT.js~\cite{amjad:ccs:2024} have been proposed. These approaches encode the
\textit{initial loading context} of various web elements in a visited web page
into graph representations and then train classifiers on these representations
to identify ATS resources.

AdGraph~\cite{iqbal:sp:2020}, WebGraph~\cite{siby:usenixsec:2022}, and
AdFlush~\cite{lee:www:2024} learn the contextual relationships among the DOM,
JS, and network. Based on these patterns, they determine whether each element
is involved in a privacy leak.
In contrast, AdCPG~\cite{lee:ccs:2023} converts each JS file into a code
property graph (CPG)~\cite{yamaguchi:2014:oakland}, which captures both
syntactic and semantic information of the code. Using this representation, it
learns common patterns across ATS scripts.
These context-based ML approaches are robust against URL-based evasion and can
detect previously unknown ATS resources beyond the coverage of filter lists.

\section{Motivation} \label{s:motivation}

We argue that all state-of-the-art ATS blocking approaches share a critical
limitation, which some of them acknowledged in their
papers~\cite{amjad:ccs:2024,lee:ccs:2023}:
they do not take into account ATS scripts dynamically loaded by
\textit{user interactions} and instead focus only on behaviors crawled in the
initial loading context.

\begin{figure}[bt]
    \centering
    \includegraphics[width=\linewidth]{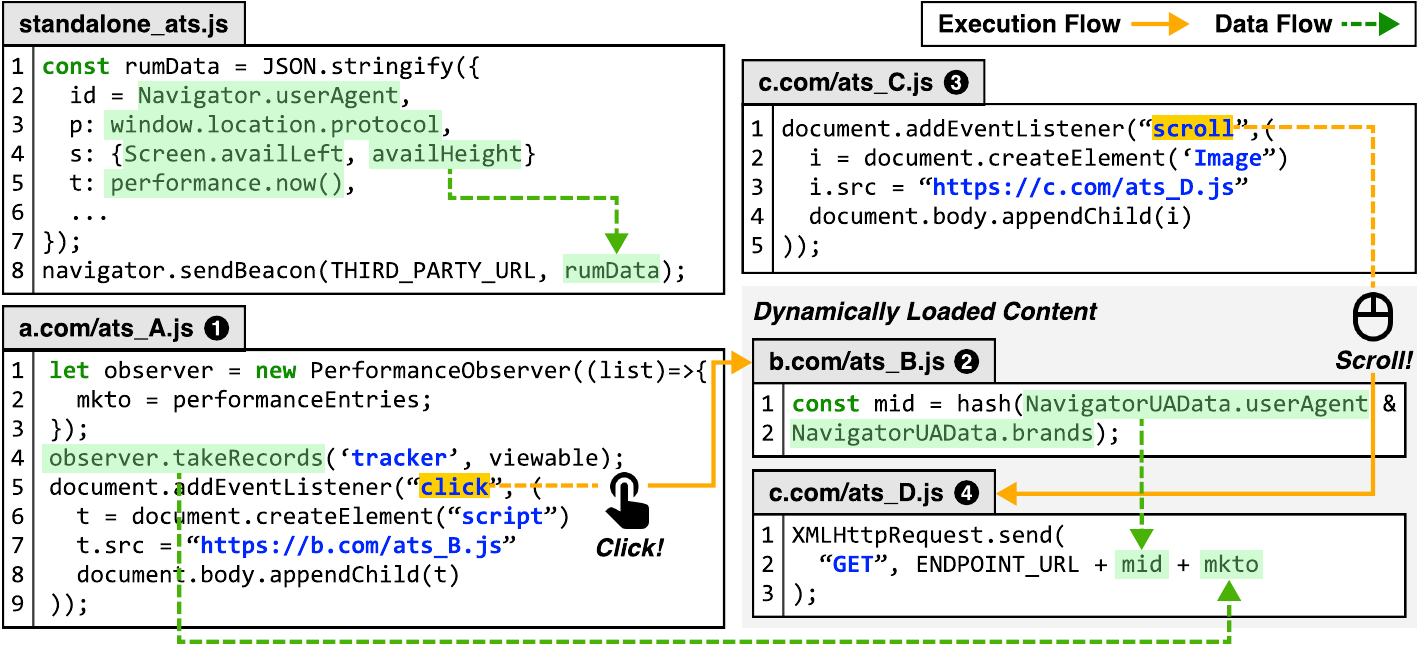}
     \vspace{-1.5em}
    \caption{Examples of ATS scripts.}

     \vspace{-1em}
    \label{fig:motivative}
\end{figure}

Indeed, our analysis shows that user interactions surface about
\interactionLoadedATSRate$\times$ as many ATS scripts as the initial page load,
yet state-of-the-art tools suffer an average recall drop of 11.87\% on these
interaction-triggered scripts, ranging from 8.52\% for WebGraph to 16.01\% for
NoT.js~(\S\ref{ss:comparison}).

\textit{Why do existing ATS blocking tools fail to detect ATS scripts loaded by
user interactions?}
Our analysis revealed the root cause of this degradation: ATS behaviors were
often fragmented across multiple JS files dynamically loaded through user
interactions.

\noindent{\textbf{Fragmented ATS scripts.}}
User tracking is often carried out across multiple JS files, frequently from
different origins. We refer to such resources as \textit{fragmented ATS
scripts}.
Unlike standalone ATS scripts, fragmented scripts collaboratively collect,
process, and exfiltrate user data.
These scripts are typically loaded dynamically in response to user
interactions~\cite{muthu:www:2025, liu:www:2025, amjad:ccs:2024}.
Our analysis shows that \fragmentedInteractionRate\% of the ATS scripts loaded through user interactions are
fragmented~(\S\ref{ss:detection}).

The execution sequence of
\ballnumber{1}$\rightarrow$\ballnumber{2}$\rightarrow$\ballnumber{3}$\rightarrow$\ballnumber{4}
in Figure~\ref{fig:motivative} illustrates a real-world example of
collaboration among fragmented scripts.
\ballnumber{1}
In \texttt{ats\_A.js},
Lines~\hyperref[fig:motivative]{1}--\hyperref[fig:motivative]{3}
register a callback function that captures performance-related data
and stores it in the \texttt{mkto} variable via the \texttt{observer.takeRecords}
call in Line~\hyperref[fig:motivative]{4}.
Then,
Lines~\hyperref[fig:motivative]{5}--\hyperref[fig:motivative]{9}
register a click event listener; when the user clicks, it dynamically loads
\texttt{ats\_B.js}.
\ballnumber{2}
In \texttt{ats\_B.js}, a user-specific identifier is generated by hashing
the \texttt{userAgent} and \texttt{brands} values.
\ballnumber{3}
When the user scrolls, \texttt{ats\_C.js} dynamically loads \texttt{ats\_D.js}.
\ballnumber{4}
Finally, \texttt{ats\_D.js} exfiltrates data by combining the identifiers
gathered from the earlier scripts and sending them to an external endpoint.

Since \frag collaborate through diverse combinations of interactions, existing
ATS blocking tools fail to account for such varied loading contexts.
AdGraph, WebGraph, and AdFlush model the HTML context (\ie  relationships
between scripts, DOM elements, and network requests) only during the initial
page load.
Consequently, they cannot capture the loading contexts introduced by subsequent
user interactions, which limits their ability to detect fragmented ATS
collaborations.
AdCPG is trained on individual standalone scripts, making it
ineffective at detecting various types of \frag.

To overcome this limitation, we propose conducting \dtt while simulating user
interactions.
We treat APIs that collect user-sensitive data as taint sources (\eg
\texttt{takeRecords}, \texttt{userAge\-nt}, and \texttt{brands}) and APIs that
transmit data over the network as sinks (\eg \texttt{XMLHttpRequest.send}).
By instrumenting the browser, we dynamically track the propagation of data from
the sources to sinks. When visiting a website, we simulate user interactions
(\eg \texttt{click} and \texttt{scroll}) to identify the ATS behaviors
illustrated in Figure~\ref{fig:motivative}.

\subsection{Technical Challenges and Our Approach} \label{ss:challenges}

Identifying ATS scripts by leveraging \dtt entails two technical challenges:
(1) selecting user interactions and
(2) identifying proper taint sources.

\noindent{\textbf{Interaction selection.}}
From a proactive detection perspective, it is crucial to quickly identify ATS
resources in order to keep filter lists up to
date~\cite{easylist_report,forum,le:2023:usenixsec,hieu:2021:ndss}.
However, detecting ATS scripts that are loaded through user interactions is
challenging due to the wide range of possible interactions. While
Figure~\ref{fig:motivative} illustrates representative examples such as
\texttt{click} and \texttt{scroll}, in reality there exists a total of
\allInteractionsSpec distinct types of user interactions~\cite{events}.
Exhaustively simulating each interaction and all combinations of them is
infeasible for efficient ATS detection~(\S\ref{ss:ablation}).

\noindent{\textbf{Taint source identification.}}
Unlike traditional uses of taint tracking for vulnerability detection, where
sources are well-defined and limited~\cite{melicher:2018:ndss,
lekies:2013:ccs}, ATS scripts rely on a wide range of taint sources, including
\texttt{takeRecords}, \texttt{userAgent}, and \texttt{brands} in
Figure~\ref{fig:motivative}.
This reflects the diverse ways in which ATS scripts collect user information,
making it difficult to comprehensively identify relevant taint sources.
Moreover, including too many sources introduces noise and overhead, degrading
the performance of \dtt.

\begin{figure*}[bt]
  \centering
  \includegraphics[width=\linewidth]{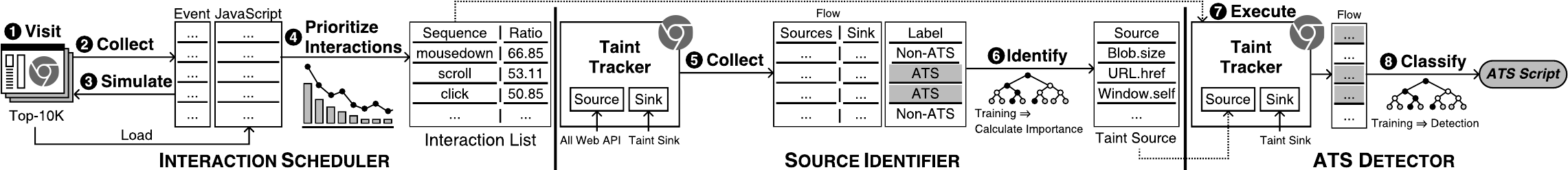}
     \vspace{-1.3em}
  \caption{\sys workflow.}
  \label{fig:overview}
     \vspace{-0.4em}
\end{figure*}

\noindent{\textbf{\ul{Our approach.}}}
We present \sys, a fully-automated system that combines \dtt with user
interaction simulation to identify ATS scripts.
\sys addresses the two aforementioned technical challenges using data-driven
techniques.

For the former challenge, we reduce the search space by scheduling interactions
that primarily influence JS loading.
Here, our intuition is that JS loading contexts are largely confined to
specific user interactions, \eg \texttt{click}, \texttt{mousedown}, and
\texttt{dragstart}, and that ATS scripts follow the same loading pattern
(Figure~\ref{fig:event_sequence_js_num}).
Therefore, we systematically prioritize these interactions to reduce the
interaction search space.

For the latter challenge, we propose automatically identifying ATS taint
sources using feature importance scores derived from a machine learning
model, rather than relying on ad-hoc API selection.
Specifically, we train a random forest (RF) model that distinguishes ATS flows
from non-ATS flows and then compute feature importance scores to select taint
sources.

Although prior work has leveraged \dtt to detect browser
fingerprinting~\cite{boussaha:popets:2024, li:ccsac:2021}, \sys differs from
such work in two key respects.
First, unlike prior work, \sys systematically simulates user interactions to
uncover tracking scripts hidden behind them (\S\ref{ss:fragmented}).
Second, whereas prior work manually defines taint sources specific to
fingerprinting behaviors, \sys automatically identifies taint sources
associated with a broader spectrum of ATS behaviors~\cite{iqbal:sp:2020,
siby:usenixsec:2022,lee:www:2024,lee:ccs:2023,amjad:ccs:2024}, including
sendBeacon-based exfiltration and LocalStorage-based tracking
(\S\ref{ss:ablation}).

\section{Design} \label{s:design}

Figure~\ref{fig:overview} shows the overall workflow of \sys, which consists of
three components: \phaseone, \phasetwo, and \phasethree. At a high level, these
components work together to conduct three steps:
(1) the \phaseone prioritizes user interactions that are most likely to load JS
resources, thereby reducing the search space of possible interactions
(\S\ref{ss:phaseone});
(2) the \phasetwo derives taint sources that are strongly associated with ATS
behaviors (\S\ref{ss:phasetwo}); and, based on the identified interactions and
taint sources,
(3) the \phasethree performs \dtt to identify ATS scripts
(\S\ref{ss:phasethree}).

Note that the \phaseone (first phase) and \phasetwo (second phase) are one-time
offline procedures for learning the prioritized interactions and taint sources,
respectively. Once learned, the \phasethree (third phase) can be applied to any
website to identify ATS scripts.
In our setup, we ran the \phaseone and \phasetwo on the Tranco
top-10K, and then applied the \phasethree to the top-10K to 12K
websites~(\S\ref{ss:setup}).

\noindent\textbf{Scope.}
Since \dtt is a time-consuming process, \sys is designed to support proactive
unknown ATS discovery, thereby assisting in the compilation and maintenance of
filter lists~\cite{iqbal:imc:2017, snyder:2020:pomacs, lee:ccs:2023,
gugelmann:popets:2015}.
That is, \sys operates as an offline analysis system; real-time in-browser
detection~\cite{lee:www:2024} is out of scope~(\S\ref{s:discussion}).

\subsection{\phaseone} \label{ss:phaseone}

The \phaseone prioritizes user interactions that websites commonly use to load
JS files.
Generally, users exhibit common interaction tendencies on websites (\eg
\texttt{click} and \texttt{mousedown}). We observe that websites frequently
load JS dynamically in response to these interactions to %
maintain responsiveness to
common user actions~(Figure~\ref{fig:motivative}).
Therefore, we systematically prioritize these interactions to increase the
chances of loading ATS scripts while reducing the search space.

To this end, \sys \ballnumber{1} visits a list of websites and applies
all possible user interactions to measure JS loading frequency. In particular,
it \ballnumber{2} collects event handlers and \ballnumber{3} simulates the
corresponding interactions while recording JS loading information. It then
\ballnumber{4} prioritizes the interactions according to the frequency of JS
loading.

\noindent\textbf{\ballnumber{1} Visiting websites.}
We visited %
the Tranco top-10K websites
to learn a prioritized interaction list.

\noindent\textbf{\ballnumber{2} Collecting event handlers.}
For each visited page, we scan the DOM and use the Chromium DevTools
Protocol~\cite{devtools_protocol} to collect the JS event listeners associated
with each DOM element. We also record the DOM location of the element to which
each listener is attached. For example, in Figure~\ref{fig:motivative}, \sys
records the \texttt{onclick} and \texttt{onscroll} listeners along with their
corresponding DOM locations (\ie XPath).

\sys supports \allInteractionsADTT user-interaction event types.
To prepare this list, we collected \allInteractionsSpec event types by
referencing the HTML standard~\cite{events}.
Among them, we excluded 47 types because they do not depend on real user
actions.
We further excluded five types that are not supported in Chrome or not executable
via the Selenium Actions API~\cite{actions_api}.
Table~\ref{tab:interaction_all} shows the list of \allInteractionsADTT
interactions supported by \sys.

\begin{table}[bt]
  \centering
  \setlength{\tabcolsep}{0.1em}{
  \scriptsize
  \renewcommand{\arraystretch}{1.1} %
  \begin{tabular*}{\columnwidth}{@{\extracolsep{\fill}}ll@{}}
    \toprule
      \textbf{Category} & \textbf{Interaction Types} \\
    \midrule
      \textbf{Mouse} &
      \makecell[l]{\texttt{click}, \texttt{dblclick}, \texttt{auxclick}, \texttt{mousedown},
                   \texttt{mouseup}, \\ \texttt{mousemove}, \texttt{mouseover}, \texttt{mouseout},
                   \texttt{mouseenter},  \texttt{wheel}, \\ \texttt{mouseleave}, \texttt{contextmenu},
                   \texttt{mousewheel}, \texttt{scroll}, \\ \texttt{scrollend}, \texttt{longpress}} \\
    \hline
      \textbf{Keyboard} &
      \makecell[l]{\texttt{keydown}, \texttt{keyup}, \texttt{keypress}, \texttt{compositionstart},\\
                   \texttt{compositionupdate}, \texttt{compositionend}} \\
    \hline
      \textbf{Form} &
      \makecell[l]{\texttt{input}, \texttt{change}, \texttt{submit}, \texttt{reset}, \texttt{invalid},\\
                   \texttt{select}, \texttt{cut}, \texttt{copy}, \texttt{paste}, \texttt{search}} \\
    \hline
      \textbf{Focus} &
      \makecell[l]{\texttt{focus}, \texttt{focusin}, \texttt{focusout}, \texttt{blur}} \\
    \hline
      \textbf{Touch \& Pointer} &
      \makecell[l]{\texttt{touchstart}, \texttt{touchmove}, \texttt{touchend}, \texttt{pointermove},\\
                   \texttt{touchcancel}, \texttt{touch}, \texttt{tap}, \texttt{pointerdown}, \texttt{pointerup}, \\
                    \texttt{pointercancel},
                   \texttt{pointerover}, \texttt{pointerenter}, \\ \texttt{pointerout},
                   \texttt{pointerleave}, \texttt{swipe}} \\
    \hline
      \textbf{Drag \& Drop} &
      \makecell[l]{\texttt{dragenter}, \texttt{drag}, \texttt{dragstart}, \texttt{dragend},\\
                   \texttt{dragover}, \texttt{dragleave}, \texttt{drop}, \texttt{toggle}} \\
    \hline
      \textbf{Media} &
      \makecell[l]{\texttt{pause}, \texttt{seeking}, \texttt{seeked}, \texttt{timeupdate}} \\
    \hline
      \textbf{Page} &
      \makecell[l]{\texttt{close}, \texttt{resize}, \texttt{fullscreenchange},\\
                   \texttt{hashchange}, \texttt{enterfullscreen}} \\
    \hline
      \textbf{Volume} &
      \makecell[l]{\texttt{volumechange}, \texttt{volume-button-clicked},\\
                   \texttt{volume-drag-released}, \texttt{volume-updated}} \\
    \bottomrule
  \end{tabular*}}

     \vspace{-0.4em}
  \caption{A list of \allInteractionsADTT user interaction types supported by \sys, grouped by category.}
  \label{tab:interaction_all}
     \vspace{-1em}
\end{table}

\noindent\textbf{\ballnumber{3} Simulating user interactions.}
Starting from a collected list of DOM event handlers, we use Selenium Actions
API~\cite{actions_api} to simulate the corresponding user interactions (\eg
\texttt{click}, \texttt{keypress}).
While simulating these interactions, we monitor for newly loaded JS. When
new JS files are dynamically loaded, we recursively repeat steps \ballnumber{2}
and \ballnumber{3} and extend the pending actions to build a dependency-aware
\textit{interaction sequence}.
For example, if a \texttt{click} dynamically loads a script that registers a
\texttt{focus} handler, we record the sequence
"\texttt{click}$\rightarrow$\texttt{focus}" and then simulate \texttt{focus}.
We iterate until the sequence length reaches five, since longer sequences
(\ie length $\ge$ 6) rarely trigger additional scripts while significantly
increasing performance overhead (\S\ref{s:depth}).

For each interaction sequence, \sys records (1) the total number of occurrences
and (2) how many of those occurrences loaded at least one JS file.
These two pieces of data are used to prioritize interaction sequences.

During interaction simulation, we prevent navigation away from the target page.
This ensures that the simulation remains confined to the page, enabling an
unbiased and precise measurement of each interaction's contribution to JS
loading.

\noindent\textbf{\ballnumber{4} Prioritizing interaction sequences.}
Using the collected logs, we statistically infer and prioritize the user
interactions that significantly contribute to JS loading. In particular, we
prioritize interactions by computing \textit{JS loading ratio} for each
interaction sequence $i$, defined as:
\begin{equation*}
    \small
    \text{JS Loading Ratio}(i) =
    \frac{\text{Occurrences of } \textit{i} \text{ that loaded JS}}
    {\text{Total occurrences of } \textit{i}}
\end{equation*}
We then sort the interaction sequences in descending order of this
ratio, producing the scheduled list of interaction sequences.
An interaction with a higher JS loading ratio loads JS on a larger fraction of
its occurrences and
thus becomes a stronger candidate for triggering ATS
scripts~(\S\ref{ss:ablation}).
This list later serves as the input to the \phasethree, providing guidance on
which interactions to simulate.

\begin{table}[bt]
  \centering
  \newcommand{\countrow}{
    \stepcounter{rownum}\arabic{rownum}
}
  \setlength{\tabcolsep}{0.1em}{
  \scriptsize
  \renewcommand{\arraystretch}{1.1}
  \begin{tabular*}{\linewidth}{@{\extracolsep{\fill}}clrrc@{}}
    \toprule
      \textbf{Rank} & \makecell{\textbf{Interaction}\\\textbf{Sequence}} & \makecell{\textbf{Total \# of}\\\textbf{Occurrences}} & \makecell{\textbf{\# of Occurrences}\\\textbf{Loading JS}} & \makecell{\textbf{JS Loading}\\\textbf{Ratio}} \\
    \midrule
      \countrow & \texttt{click} & 49,442 & 45,773 & 92.58\% \\
      \countrow & \texttt{mousedown} & 3,220 & 2,910 & 90.37\% \\
      \countrow & \texttt{input} & 827 & 643 & 77.75\% \\
      \countrow & \texttt{touchstart} & 651 & 461 & 70.81\% \\
      \countrow & \texttt{dragstart} & 3,101 & 2,116 & 68.24\% \\
      \countrow & \texttt{submit} & 416 & 279 & 67.07\% \\
      \countrow & \texttt{scroll} & 398 & 263 & 66.08\% \\
      \countrow & \texttt{change} & 658 & 423 & 64.29\% \\
      \countrow & \texttt{mouseout} & 448 & 265 & 59.15\% \\
      \countrow & \texttt{mouseup} & 447 & 256 & 57.27\% \\
      \countrow & \texttt{keyup} & 538 & 291 & 54.09\% \\
      \countrow & \texttt{blur} & 542 & 292 & 53.87\% \\
      \countrow & \texttt{mouseleave} & 630 & 333 & 52.86\% \\
      \countrow & \texttt{focus} & 1,330 & 667 & 50.15\% \\
      \countrow & \texttt{keydown} & 2,155 & 1,031 & 47.84\% \\
      \countrow & \texttt{mouseenter} & 950 & 444 & 46.74\% \\
      \countrow & \texttt{focusout} & 151 & 67 & 44.37\% \\
      \countrow & \texttt{pointerdown} & 401 & 177 & 44.14\% \\
      \countrow & \texttt{focusin} & 177 & 78 & 44.07\% \\
      \countrow & \texttt{click$\rightarrow$mousedown} & 329 & 140 & 42.55\% \\
    \bottomrule
  \end{tabular*}}

     \vspace{-0.4em}
    \caption{Prioritized interaction sequences (top 20), ranked in descending order,
    learned from the top-10K websites.}
     \vspace{-1em}
  \label{tab:interaction_statistics}
\end{table}

Table~\ref{tab:interaction_statistics} presents the prioritized interaction
sequences (top 20) with their JS loading ratios collected from 10K websites.
The third column indicates the total number of occurrences of each
interaction sequence, and the fourth column shows how many of those occurrences
loaded at least one JS file.
The fifth column indicates the JS loading ratio.
We observed that events such as \texttt{click} (92.58\%) and
\texttt{mousedown} (90.37\%) were highly involved in JS loading, whereas longer
interaction sequences like
\texttt{click$\rightarrow$click$\rightarrow$click$\rightarrow$click} (5.20\%)
were much less likely to trigger JS loading.
Table~\ref{tab:full_interaction_statistics} in Appendix lists all
prioritized interaction sequences.

Note that since a script's ATS behavior can be observed only after the script
is loaded and executed, prioritizing JS-loading interactions maximizes the
execution surface observable by \dtt; the actual behavior discrimination is
delegated to the downstream flow classifier~(\S\ref{ss:phasethree}).
Indeed, per-interaction ATS loads closely track JS loads, validating the JS
loading ratio as a label-free prioritization signal for ATS
discovery~(Figure~\ref{fig:event_sequence_js_num}, \S\ref{ss:detection}).

We argue that our prioritization is unlikely to change drastically across
different sets of websites or browsers. This is because frequently used
human-website interactions are largely confined to common user events defined
in the HTML standard~\cite{events}, such as \texttt{click} and
\texttt{mousedown}.
Accordingly, websites commonly load JS in response to such interactions.
In our experiments, the prioritization remained largely consistent across a
diverse set of websites~(\S\ref{ss:valid_interaction}),
demonstrating the generality of our prioritization based on JS loading ratios.
We also observed that simulating our prioritized interaction sequences achieved
96.6\% event-handler coverage on the unseen 2K websites (\S\ref{ss:interaction}).

One may attempt to evade \sys by hiding tracking logic behind rarely performed
interactions, especially with knowledge of our prioritized interaction list.
However, such a strategy is largely self-defeating: although it may bypass
\sys, it would also reduce the tracker's ability to collect data from real
users, who are unlikely to trigger such interaction sequences.

To the best of our knowledge, our work is the first to systematically
prioritize user interactions guided by JS loading ratios.
Prior crawling-based approaches either simulate each interaction (and their
combinations) sequentially without
guidance~\cite{eriksson2021:oakland,sabino:ndss:2026}, or manually simulate
only a limited set of predefined interactions (\eg clicking and
scrolling)~\cite{amjad:ccs:2024, muthu:www:2025,liu:www:2025}. Such unguided
strategies are inefficient for ATS detection under limited time
constraints~(\S\ref{ss:ablation}).

\subsection{Source Identification} \label{ss:phasetwo}

The \phasetwo collects taint sources involved in ATS behaviors.
ATS scripts tend to invoke a different set of APIs than non-ATS
scripts~\cite{wu:esp:2016}.
In this phase, we aim to automatically capture this tendency in a data-driven
manner to derive an optimized set of taint sources.

In particular, we collect ATS and non-ATS flow datasets, where each flow is
represented as a binary feature vector indicating whether each API is used in
the flow. We then train a random forest (RF) model to distinguish ATS flows
from non-ATS flows and compute feature importance scores to select taint
sources.

To achieve this, \sys first \ballnumber{5} executes \dtt (DTT) while treating
\textbf{\textit{all web APIs}} as taint sources.
Note that conducting DTT in this phase is not for detecting ATS scripts but for
collecting flow datasets (\ie both ATS and non-ATS flows) used for training.
We then \ballnumber{6} train an RF model on the collected flows to derive APIs
that contribute to predicting ATS flows.

\noindent\textbf{\ballnumber{5} Collecting flow datasets via DTT.}
Since ATS behavior is characterized by the combination of collected data
rather than any individual source, we group all flows reaching the same sink
invocation into an \textit{aggregated flow}: the set of source APIs whose
tainted data reaches the sink, together with the JS files containing the
source and sink call sites.
To collect aggregated flows, we visited the top-10K websites using an
instrumented browser equipped with the taint tracking engine (refer to
\S\ref{ss:setup}). For taint tracking, we prepared the following sources and
sinks:

\begin{table}[bt]
  \centering
  \setlength{\tabcolsep}{0.1em}{
  \scriptsize
  \renewcommand{\arraystretch}{1.1}
  \begin{tabular*}{\linewidth}{@{\extracolsep{\fill}}ll@{}}
    \toprule
      \textbf{Category} & \textbf{Sinks}
      \\
      \midrule
      \textbf{Communication} & \makecell[l]{\texttt{Client.postMessage}, \texttt{Window.postMessage},\\
                                            \texttt{DedicatedWorkerGlobalScope.postMessage},\\
                                            \texttt{MessagePort.postMessage}, \texttt{Worker.postMessage},\\
                                            \texttt{ServiceWorker.postMessage}}
      \\\hline
      \textbf{Navigation} & \makecell[l]{\texttt{History.pushState}, \texttt{History.replaceState},\\
                                         \texttt{Window.open}}
      \\\hline
      \textbf{Network} & \makecell[l]{\texttt{EventSource.url}, \texttt{HTMLIFrameElement.src},\\
                                      \texttt{HTMLImageElement.src}, \texttt{HTMLLinkElement.href},\\
                                      \texttt{HTMLObjectElement.data}, \texttt{HTMLElement.src},\\
                                      \texttt{HTMLScriptElement.src}, \texttt{Location.assign},\\
                                      \texttt{Location.replace}, \texttt{Navigator.sendBeacon},\\
                                      \texttt{RTCDataChannel.send}, \texttt{WebSocket.send},\\
                                      \texttt{XMLHttpRequest.send}, \texttt{Window.fetch}}
      \\
      \bottomrule
  \end{tabular*}}

     \vspace{-0.4em}
  \caption{List of \ourSink sink APIs and their corresponding categories.}

     \vspace{-1em}
  \label{tab:sink_list}
\end{table}

\begin{itemize}
\item \textit{Sources.} We treated all available web APIs~\cite{webapis} as
    taint sources. By referencing the HTML standard~\cite{whatwg} and the
    ECMAScript specification~\cite{ecma}, we collected \allWebAPIs APIs,
    which serve as taint sources in the \phasetwo.
\item \textit{Sinks.} We collected \ourSink APIs that send data (\eg
    \texttt{fetch} and \texttt{XMLHttpRequest}) by referencing prior
        work~\cite{iqbal:sp:2020, lee:ccs:2023,
    siby:usenixsec:2022} and the ECMAScript specification.
    Because the ultimate goal of ATS scripts is to exfiltrate information, the
        number of sinks is limited, so we manually curated this set.
        Table~\ref{tab:sink_list} lists the \ourSink sink APIs and their
        categories; the ``Sinks'' row in Table~\ref{tab:ats_types} explains the
        meaning of each category.
\end{itemize}

Note that we do not apply user interactions during this collection phase.
Since source identification focuses on APIs rather than loading or
fragmentation contexts, we use flows collected during the initial page load as
a practical basis for deriving the source set. We empirically observed that
these initial-load flows provide sufficient API coverage for deriving general
taint sources for ATS behavior detection~(\S\ref{ss:detection} and
\S\ref{ss:ablation}).
Additionally, applying user interactions while dynamically tracking flows from
all \allWebAPIs APIs incurs substantial overhead and quickly leads to
out-of-memory failures even on our 512 GB machine (\S\ref{ss:setup}).

Through this process, \sys extracted \allFlowsTenK unique aggregated
flows\footnote{We conservatively deduplicated syntactically identical
aggregated flows that share the same set of source-containing scripts and the
same sink-containing script.} and identified \allJSTenK unique JS files
involved in those flows.
We then labeled each aggregated flow by its containing script: flows that
included any ATS scripts were labeled \textit{ATS}, and all others were
labeled \textit{non-ATS}.
Here, to determine whether a script is ATS or non-ATS, we leveraged eight
filter lists (see \S\ref{ss:detection}).
As a result, we obtained 21,518 \textit{ATS} flows and 126,785 \textit{non-ATS}
flows.

\noindent\textbf{\ballnumber{6} Identifying taint sources using the RF model.}
Since all APIs are treated as taint sources, aggregated flows labeled as
\textit{ATS} may include non-ATS sources, and flows labeled as
\textit{non-ATS} may include ATS-related sources.
For example, consider the following three aggregated flows, where APIs
\texttt{A}, \texttt{B}, and \texttt{E} are assumed to be correlated with ATS
behaviors:
\begin{itemize}
        \small

\item Flow \#1: source(\texttt{\textcolor{red!60!black}{A},\textcolor{red!60!black}{B},C,\textcolor{red!60!black}{E}}) $\rightsquigarrow$ sink(\texttt{fetch}), label: \textit{ATS}
\item Flow \#2: source(\texttt{\textcolor{red!60!black}{A},C,D}) \hspace{0.75em} $\rightsquigarrow$ sink(\texttt{fetch}), label: \textit{Non-ATS}
\item Flow \#3: source(\texttt{\textcolor{red!60!black}{B},C,D}) \hspace{0.75em} $\rightsquigarrow$ sink(\texttt{fetch}), label: \textit{Non-ATS}
\end{itemize}
Although Flow \#1 belongs to an ATS script, it contains \texttt{C}, which is
not related to ATS behaviors. Conversely, Flow \#2, labeled as non-ATS,
includes \texttt{A}. Our goal is to identify the
sources correlated with ATS behaviors (\eg \texttt{A}, \texttt{B}, and
\texttt{E}) and use them as taint sources.

To this end, we recast taint source identification as computing
feature importance scores from a trained RF model.

\noindent\textit{\ul{Training.}} We first represent each flow as a binary feature
vector $\mathbf{x} \in {\{0,1\}}^N$, where $N$ denotes the total number of
unique APIs observed in the datasets. Each dimension $x_i$ indicates whether
API $i$ appears in the flow's source set (1) or not (0).
For example, given the APIs \texttt{A}, \texttt{B}, \texttt{C}, \texttt{D}, and
\texttt{E} observed in the above example, the feature vector for Flow \#1 is
\texttt{[1,1,1,0,1]}.
We then train an RF model on the collected flow datasets to classify a given
flow as \textit{ATS} or \textit{non-ATS}.

\noindent\textit{\ul{Calculating feature scores}.} After training, we compute feature importance scores, which quantify how much
each feature (\ie each API) contributes to classifying a given flow as an ATS
flow.
In detail, for each source API, we compute its TreeSHAP
value~\cite{lundberg:2020,lundberg:2018}, which quantifies the API's
contribution to the model's classification of a flow as \textit{ATS}.
For each source API \textit{s}, TreeSHAP assigns a contribution score that
reflects how much the presence of \textit{s} shifts the model's prediction in
favor of \textit{ATS} over \textit{non-ATS}, averaged over all decision paths
in the ensemble.
In Appendix~\ref{ss:treeshap}, we describe the details of how the TreeSHAP
value for each feature is computed.

A TreeSHAP score greater than 0 indicates that the API contributes to
\textit{ATS} detection, suggesting a positive correlation with ATS behaviors.
Therefore, we select only the APIs whose scores exceed 0 as taint sources,
resulting in a total of \ourSource identified taint sources
(Table~\ref{tab:source_list_full} in Appendix).
Table~\ref{tab:source_list} shows the top five taint sources per category along
with their importance scores, and the ``Sources'' row in
Table~\ref{tab:ats_types} explains the meaning of each category.

Although filter lists are known to be incomplete~\cite{chen:2021:oakland,
lin:2022:www, iqbal:imc:2017}, our source identification remains resilient to
such label noise: rather than trusting individual labels, it selects sources
based on feature-importance scores aggregated across all \allFlowsTenK flows
(Step~\ballnumber{6}), so a small fraction of mislabeled flows barely shifts
the resulting API ranking.
Indeed, across a diverse set of websites, our source identification yields an
almost identical source set and maintains an accuracy above
92\%~(\S\ref{ss:robustness}).

\begin{table}[bt]
  \centering
  \setlength{\tabcolsep}{0.1em}{
  \scriptsize
  \renewcommand{\arraystretch}{1.1}
  \begin{tabular*}{\linewidth}{@{\extracolsep{\fill}}ll@{}}
    \toprule
      \textbf{Category} & \textbf{Sources}  \\
    \midrule
      \textbf{Environment}
      & \makecell[l]{\texttt{MessageEvent.origin}, \texttt{Window.location}, \texttt{URL.origin}, \\
                     \texttt{Location.ancestorOrigins},
                     \texttt{HTMLDocument.location}}
      \\\hline
      \textbf{Behavior}
      & \makecell[l]{\texttt{Window.history}, \texttt{Window.setTimeout},
                     \texttt{Event.target}, \\ \texttt{Window.visualViewport},
                     \texttt{Window.pageYOffset} }
      \\\hline
      \textbf{Storage}
      & \makecell[l]{\texttt{Document.cookie}, \texttt{Window.sessionStorage}, \\
                     \texttt{Storage.getItem}, \texttt{Window.localStorage},\\
                       \texttt{DOMStringList.length} }
      \\\hline
      \textbf{DOM Access}
      & \makecell[l]{\texttt{Window.document}, \texttt{Document.currentScript},\\
                     \texttt{Document.getElementById},\\
                     \texttt{Document.createElement}, \texttt{Node.nodeType}}
      \\\hline
      \textbf{Aggregation}
      & \makecell[l]{\texttt{Window.atob}, \texttt{Window.btoa}, \texttt{JSON.stringify},\\
                    \texttt{Window.crypto}, \texttt{Crypto.getRandomValues}}
      \\
    \bottomrule
  \end{tabular*}}
     \vspace{-0.4em}
  \caption{List of our taint sources (the top five sources per category).}
  \label{tab:source_list}
     \vspace{-1em}
\end{table}

\subsection{\phasethree} \label{ss:phasethree}

Given a prioritized interaction list and taint sources, the \phasethree
identifies previously unknown ATS scripts.
Specifically, it \ballnumber{7} visits a target website using a browser
equipped with the DTT engine and simulates interaction sequences. It then
\ballnumber{8} classifies each resulting aggregated flow as ATS or non-ATS
using an ML model to identify ATS scripts.

In this phase, we use 2K test websites from the Tranco top-10K to 12K
range, held out from the training data used by the \phaseone and the
\phasetwo.

\noindent\textbf{\ballnumber{7} Executing DTT with prioritized interactions.}
\sys visits each website under test with the DTT engine. Here, DTT is
executed with the \ourSource taint sources defined by the \phasetwo and the
same sinks defined in \S\ref{ss:phasetwo}.
For each visited website, \sys simulates interaction sequences according to the
prioritized list produced in \S\ref{ss:phaseone}.
In this way, \sys maximizes the efficiency of ATS detection by leveraging
optimized taint sources and guided interaction sequences.

As a running example, consider the fragmented ATS scripts in
Figure~\ref{fig:motivative}; \sys observes their behaviors as follows:
\begin{itemize}
        \small
\item Page visit: \texttt{ats\_A.js} stores the performance data returned by
        the source \texttt{takeRecords} into \texttt{mkto}, which becomes
        tainted
\item Simulated \texttt{click}: \texttt{ats\_B.js} is loaded and hashes the
        values of the sources \texttt{userAgent} and \texttt{brands} into
        \texttt{mid}, which likewise becomes tainted
\item Simulated \texttt{scroll}: \texttt{ats\_C.js} loads \texttt{ats\_D.js},
        which sends the tainted \texttt{mid} and \texttt{mkto} to the sink
        \texttt{XMLHttpRequest.send}
\item Reported aggregated flow: source(\texttt{takeRecords}, \texttt{userAgent},
        \texttt{brands}) $\rightsquigarrow$ sink(\texttt{XMLHttpRequest.send})
\end{itemize}
Since the sources and sink of this aggregated flow are scattered across
\texttt{ats\_A.js}, \texttt{ats\_B.js}, and \texttt{ats\_D.js} and are
connected only through user interactions, tracking the flow allows \sys to
identify all three fragmented ATS scripts in Step~\ballnumber{8}, which are
invisible in the initial loading context.
For each visited website, we set a 30-minute timeout~(\S\ref{ss:timeout_validation})
so that testing does not get stuck on a single webpage.

\noindent\textbf{\ballnumber{8} Classifying ATS scripts.}
Note that not all aggregated flows obtained by DTT in Step \ballnumber{7} are
ATS flows.
Unlike traditional vulnerability detection, ATS behavior is not characterized
by an API whose presence alone directly indicates privacy-harm
behavior~\cite{jovanovic:2006:oakland, enck:2010:osdi}.
Although our \ourSource taint sources are strongly associated with ATS
behaviors, individual sources may also appear in benign scripts when considered
in isolation.

For example, Flow \#2 described in \S\ref{ss:phasetwo} is a non-ATS flow even
though it contains an ATS-related source (\ie \texttt{A}).
Suppose that \texttt{A} corresponds to \texttt{window.performance}.
Although this API is frequently used by ATS scripts, it is also widely used for
benign performance measurement.
Therefore, directly treating all DTT-observed flows as ATS flows would lead to
many false positives.

More generally, whether a flow is ATS depends on the combination of source APIs
rather than on any single source alone.
For example, a flow containing both \texttt{window.performance} and
\texttt{document.cookie} is more indicative of tracking
behavior~\cite{siby:usenixsec:2022}.
To capture such non-linear interactions among APIs within an ATS flow, we
employ an XGBoost model.

\noindent\textit{\ul{Training.}}
This XGBoost model is trained on the \allFlowsTenK flows obtained in the
\phasetwo (\S\ref{ss:phasetwo}), but we prune the feature space before
training. Specifically, we remove APIs that are not included in our \ourSource
taint sources.
For example, for the above example, only \texttt{A}, \texttt{B}, and \texttt{E}
are included in the feature vector, resulting in the following dataset:
\begin{itemize}
        \small
\item Flow \#1: [1, 1, 1], label: \textit{ATS}
\item Flow \#2: [1, 0, 0], label: \textit{Non-ATS}
\item Flow \#3: [0, 1, 0], label: \textit{Non-ATS}
\end{itemize}
We train the XGBoost model using 5-fold cross-validation and
select the model from the fold achieving the best validation performance.

This XGBoost model is different from the RF model used in the \phasetwo
(\S\ref{ss:phasetwo}), which separates ATS and non-ATS flows over the entire
flow dataset. Instead, given flows detected via ATS taint sources, the XGBoost
model captures how strongly the specific combination of involved source APIs is
associated with ATS behavior.

\noindent\textit{\ul{Detection.}}
Each test flow observed in Step \ballnumber{7} is converted into the same
feature representation used in training and queried against the selected
XGBoost model to determine whether it exhibits ATS behavior.
Finally, among the JS files involved in an ATS flow, we label only those that
contain at least one taint source or at least one taint sink in that flow as
ATS scripts.

Note that, unlike other ML-based approaches~\cite{iqbal:sp:2020,
iqbal:imc:2017, lee:www:2024, lee:ccs:2023}, \sys provides concrete
explanations for its detection results, which greatly facilitates debugging.
Each detected flow directly reveals the underlying code locations, enabling precise
analysis of ATS behaviors.

\section{Evaluation}

We evaluate the efficacy of \sys in identifying ATS scripts
(\S\ref{ss:detection}) and compare it against state-of-the-art ATS blocking
tools (\S\ref{ss:comparison}).
We then analyze patterns of \frag (\S\ref{ss:fragmented}).
We further conduct an ablation study to assess the contribution of each
technical component (\S\ref{ss:ablation}).
In addition, we analyze the effectiveness of interaction simulation in terms of
event-handler coverage and consent banner impact (\S\ref{ss:interaction}).
We also demonstrate \sys's practical value for filter-list maintenance by
identifying ATS scripts at scale~(\S\ref{ss:deployment}).
Finally, we present a case study of the identified ATS behaviors
(\S\ref{ss:case}).

\subsection{Experimental Setup} \label{ss:setup}

We conducted experiments on a server running Ubuntu 24.04 with an Intel Xeon
Platinum 8460Y+ CPU (160 cores) and 512 GB of main memory.

\noindent{\textbf{Implementation.}}
We implemented \sys in Python 3.10.
To simulate user interactions, we used Black Widow~\cite{eriksson2021:oakland}.
For \dtt, we built \sys on PanoptiChrome~\cite{kanyal:2024:www}, which performs
taint tracking inside V8 at the granularity of primitive values (\eg strings and
numbers) and object properties with low runtime overhead.
We extended PanoptiChrome in two ways:
(1) implicit-flow tracking, which propagates taint through control-flow dependencies,
covering untaken branches, primitive flags, and branch-dependent sink calls; and
(2) storage-level taint tracking, which records taint labels at storage writes
(localStorage, cookies) and re-attaches them on the matching reads,
so exfiltrated values keep their original source labels.

\noindent\textbf{User interactions and taint sources.}
Our prioritized interaction sequences (\S\ref{ss:phaseone}) and taint sources
(\S\ref{ss:phasetwo}) were derived from the Tranco top-10K websites.
Table~\ref{tab:full_interaction_statistics} in Appendix presents the
prioritized interaction sequences, ranked by their JS loading ratios
(\S\ref{ss:phaseone}).
Table~\ref{tab:source_list_full} shows the \ourSource taint sources
derived using RF-based feature importance scores~(\S\ref{ss:phasetwo}).

In \S\ref{ss:robustness}, we demonstrate the generality of our
interaction scheduling and source identification.
In particular, we perform 5-fold cross-validation on top-10K websites to show
that the prioritized interaction lists, taint source sets, and their
corresponding detection results remain consistent across folds.

\noindent{\textbf{Evaluation dataset.}}
To avoid bias when evaluating \sys's detection capability, we constructed a
separate evaluation dataset of 2K websites drawn from the Tranco top-10K to 12K
range. This scale is consistent with prior work~\cite{iqbal:sp:2020,siby:usenixsec:2022,lee:www:2024}.

\begin{table}[bt]
  \centering
  \newlength\replength
\newcommand\repfrac{.6}
\newcommand\dashfrac[1]{\renewcommand\repfrac{#1}}
\setlength\replength{6pt}
\newcommand\gogo{.3pt}
\newcommand\tdashfill[1][\repfrac]{\cleaders\hbox to \replength{%
  \smash{\rule[\arraystretch\ht\strutbox]{\repfrac\replength}{\gogo}}}\hfill}
\newcommand\tabdashline{%
  \makebox[0pt][r]{\makebox[\tabcolsep]{\tdashfill\hfil}}%
  \makebox[0pt][l]{\makebox[\columnwidth]{\tdashfill\hfil}}%
  \\[-\arraystretch\dimexpr\ht\strutbox+\dp\strutbox\relax]%
}
\newcommand\tdotfill[1][\repfrac]{\cleaders\hbox to \replength{%
  \smash{\raisebox{\arraystretch\dimexpr\ht\strutbox-.1ex\relax}{.}}}\hfill}
\newcommand\tabdotline{%
  \makebox[0pt][r]{\makebox[\tabcolsep]{\tdotfill\hfil}}\tdotfill\hfil%
  \makebox[0pt][l]{\makebox[\tabcolsep]{\tdotfill\hfil}}%
  \\[-\arraystretch\dimexpr\ht\strutbox+\dp\strutbox\relax]%
}
  \setlength{\tabcolsep}{0.1em}{
  \footnotesize
  \renewcommand{\arraystretch}{1}
  \begin{tabular*}{\linewidth}{@{\extracolsep{\fill}}lccc@{}}
    \toprule
    & \textbf{Initial Context} & \textbf{User Interactions} & \textbf{Total} \\
    \midrule
    \textbf{\# of Valid Websites}         & - & - & 1,799 \\
    \textbf{Execution Time}         & - & - & 6h 54m\\
    \textbf{\# of Detected Flows}         & 1,598 & 2,530 & \allFlowsTwoK \\
    \textbf{\# of Loaded JS Files}        & 966 & 1,618 & \allJSTwoK \\\hline

      \multicolumn{4}{l}{\cellcolor{gray!20}\hspace{0.2em}\textbf{\textit{Ground Truth Labeling}}}  \\
    \hspace{0.2em}┣ ATS Scripts & 110 & 277 & 387 \\
      \hspace{0.2em}┃\hspace{0.1em}┗ Fragmented Scripts & 18 (16.36\%) & 186 (67.15\%) & 204 (52.71\%) \\
    \hspace{0.2em}┗ Non-ATS Scripts & 856 & 1,341 & 2,197 \\ \tabdashline

      \textbf{Precision} & 95.41\% & 98.51\% & 97.62\% \\
      \textbf{Recall}    & 94.55\% & 95.67\% & 95.35\% \\
      \textbf{Accuracy}  & 98.86\% & 99.01\% & 98.96\% \\

    \bottomrule
  \end{tabular*}}
     \vspace{-0.4em}
  \caption{Overall results of \sys on the 2K websites.}
  \label{tab:adtt_results}
     \vspace{-1em}
\end{table}

\begin{table*}[!t]
  \centering
  \centering
  \setlength{\tabcolsep}{0.35em}{
  \footnotesize
  \renewcommand{\arraystretch}{1}
  \setlength{\aboverulesep}{0pt}\setlength{\belowrulesep}{0pt}
  \setlength{\extrarowheight}{2pt}
  \begin{tabularx}{\linewidth}{@{}l|YYY|YYY|YYY@{}}
    \toprule
      \multicolumn{1}{l|}{\multirow{2.4}{*}{\textbf{Tools}}} & \multicolumn{3}{c|}{\textbf{Initial Loading Context}} & \multicolumn{3}{c|}{\textbf{User Interactions}} & \multicolumn{3}{c}{\textbf{Total}} \\
    \cmidrule(l{\tabcolsep}r{\tabcolsep}){2-4} \cmidrule(l{\tabcolsep}r{\tabcolsep}){5-7} \cmidrule(l{\tabcolsep}r{\tabcolsep}){8-10}
    & \textbf{Precision} & \textbf{Recall} & \textbf{Accuracy} &
      \textbf{Precision} & \textbf{Recall} & \textbf{Accuracy} &
      \textbf{Precision} & \textbf{Recall} & \textbf{Accuracy} \\
    \midrule
      AdGraph
          & 80.49\% & 79.52\% & \adgraphInitAcc\%
          & 71.58\% & 66.34\% & \adgraphInteractionAcc\%
          & 74.26\% & 70.14\% & \adgraphAcc\% \\
 \rowcolor{gray!15}    WebGraph
          & 83.33\% & 85.23\% & \webgraphInitAcc\%
          & 77.78\% & 76.71\% & \webgraphInteractionAcc\%
          & 79.41\% & 79.15\% & \webgraphAcc\% \\
      AdFlush
          & 82.89\% & 81.82\% & \adflushInitAcc\%
          & 79.10\% & 73.30\% & \adflushInteractionAcc\%
          & 80.24\% & 75.75\% & \adflushAcc\% \\
   \rowcolor{gray!15}    AdCPG
          & 81.69\% & 80.56\% & 95.70\%
          & 77.92\% & 67.42\% & 91.26\%
          & 79.11\% & 71.20\% & 92.92\% \\
      NoT.js
          & 86.02\% & 85.11\% & 96.71\%
          & 77.40\% & 69.10\% & 91.36\%
          & 80.07\% & 73.70\% & 93.36\% \\
     \rowcolor{gray!15}  \textbf{\sys}
          & \textbf{95.41\%} & \textbf{94.55\%} & \textbf{\adttInitAcc\%}
          & \textbf{98.51\%} & \textbf{95.67\%} & \textbf{\adttInteractionAcc\%}
          & \textbf{97.62\%} & \textbf{95.35\%} & \textbf{\adttAcc\%} \\
    \bottomrule
  \end{tabularx}
}

     \vspace{-0.4em}
  \caption{Comparison of \sys against prior approaches. Each tool is tested
          on the JS files it can classify, using the corrected ground truth
          from \S\ref{ss:detection}.}
  \label{tab:comparison}
     \vspace{-2.1em}
\end{table*}

\subsection{ATS Script Detection} \label{ss:detection}

Table~\ref{tab:adtt_results} summarizes the overall results of \sys on the 2K
websites.
Out of the 2K websites, 1,799 were successfully accessed.
For each valid website, we ran \sys with a 30-minute timeout
(\S\ref{ss:timeout_validation}). In total, executing \sys took about 7 hours.
As a result, we observed 5,827 script loads corresponding to \allJSTwoK unique
JS files after deduplication by content hash.

\noindent\textbf{Ground truth labeling.} To label the \allJSTwoK JS files, we
followed the filter-list-based labeling approach adopted in prior studies.
In particular, we used eight filter lists to derive the ground-truth labels.
They are EasyList~\cite{elist}, EasyPrivacy~\cite{eprivacy}, Peter
Lowe's List~\cite{peterlow}, Fanboy's Social~\cite{fansocial}, the Anti-Adblock
Warning Removal list~\cite{warning}, uBlock Origin Privacy~\cite{uprivacy},
AdGuard Tracking~\cite{adtrack}, and Fanboy's Annoyance~\cite{foy}. These eight
lists were collectively used in
prior ATS detection studies~\cite{iqbal:sp:2020, siby:usenixsec:2022,
lee:ccs:2023, lee:www:2024}.
Following prior work, a JS file was labeled as ATS if it matched at least one
rule in any of the eight filter lists; otherwise, it was labeled as non-ATS.

This initial labeling identified 258 ATS and 2,326 non-ATS scripts.
However, because filter lists are known to have limited coverage of previously
unknown ATS scripts~\cite{chen:2021:oakland, lin:2022:www, iqbal:imc:2017,
lee:ccs:2023}, we manually reviewed all 2,326 scripts initially labeled as
non-ATS.
Note that we conservatively labeled a script as ATS only when there was clear
evidence of ATS behavior criteria established in prior
work~\cite{iqbal:sp:2020, snyder:2020:pomacs, iqbal:imc:2017,
le:2023:usenixsec, enck:2010:osdi, chen:2021:oakland} (refer to
\S\ref{s:manual}).
As a result, 129 scripts were relabeled from non-ATS to ATS, yielding 387 ATS
and 2,197 non-ATS scripts.

Note that our dataset is not biased toward ATS flows successfully executed by
\sys. We evaluate at the JS-file level over all scripts loaded during the
crawl, regardless of whether their specific execution paths were exercised, and
derive their ground-truth labels independently using filter lists and manual
validation. This evaluation setting, which considers JS files loaded during
crawling, is also consistent with prior ATS detection
studies~\cite{iqbal:sp:2020, siby:usenixsec:2022, lee:www:2024, lee:ccs:2023}.

\noindent\textbf{Detection results.} Overall, \sys achieved a precision of
97.62\%, recall of 95.35\%, and accuracy of 98.96\% on the \allJSTwoK JS files
with the labeled dataset.
Note that \sys detected 125 ATS scripts that were missed by the filter lists.
This shows that \sys not only accurately detects known ATS scripts but also
discovers previously unknown ones, thereby augmenting incomplete filter lists.

We observed that \sys produced nine false positives (FPs) and 18 false
negatives (FNs).

\noindent{\textbf{FPs.}}
The nine FPs were benign scripts that transmit user information but do not
exhibit tracking behaviors.
For example, we observed non-ATS scripts that collect window size and
resolution to load appropriately sized images, or collect video playback
statistics.
These scripts use source and sink combinations similar to those of ATS
behaviors, leading \sys to misclassify them as ATS.

\noindent{\textbf{FNs.}}
Among the 18 FNs, nine cases stem from code paths that are not reached during
dynamic analysis. For example, certain ATS behaviors are triggered only under
specific conditions (\eg  when a scroll reaches a certain point or when a
particular URL parameter exists). In such cases, \sys fails to reach the
corresponding flows.
The remaining nine FNs involve source API combinations that closely resemble
non-ATS behaviors.
For instance, a subset of these scripts is matched by Fanboy's
Annoyance~\cite{foy}, whose rules may target UI annoyances. Consequently, their
API usage closely resembles that of non-ATS scripts, making them difficult for
\sys to distinguish.

\begin{figure}[bt]
\centering
  \includegraphics[width=\linewidth]{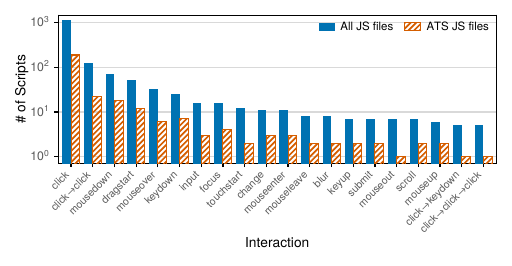}
    \vspace{-2.1em}
  \caption{Number of loaded JS scripts and ATS scripts per interaction
    sequence on the 2K websites.}
    \label{fig:event_sequence_js_num}
    \vspace{-1em}
\end{figure}

\noindent{\textbf{Interaction-triggered ATS scripts.}}
We found that user interactions loaded \interactionLoadedATSRate$\times$ as
many ATS scripts as the initial page load~(Table~\ref{tab:adtt_results}).
Figure~\ref{fig:event_sequence_js_num} shows which interaction sequences
contribute to loading JS files and, among them, ATS scripts.

We observed that the ranking of interaction sequences by JS loading closely
matches their ranking by ATS script loading.
Events such as \texttt{click} and \texttt{mousedown} were
highly involved in loading ATS scripts, whereas longer interaction sequences
like \texttt{click}$\rightarrow$\texttt{keydown} were much less involved in
triggering ATS behaviors. This trend aligns with the tendencies observed in our
prioritized interaction list (Table~\ref{tab:full_interaction_statistics}).
These observations show that per-interaction ATS loads closely track JS loads,
supporting the JS loading ratio as a label-free prioritization signal for ATS
discovery.

Interestingly, \fragmentedInteractionRate\% of the interaction-triggered ATS
scripts were fragmented, compared with only 16.36\% during the initial loading
context, revealing strong relationships between user interactions and \frag.
Here, we considered a script within an ATS flow to be fragmented if it contained
at least one source or at least one sink without the corresponding counterpart.
These results highlight that simulating prioritized user interactions, which
has been overlooked in prior work, is an essential component for identifying
ATS scripts.

\begin{figure*}[!t]
  \vspace{1em}
  \centering
  \begin{minipage}[b]{0.395\textwidth}
    \centering
      \centering
  \setlength{\tabcolsep}{0.2em}{
  \scriptsize
  \renewcommand{\arraystretch}{1.1}
  \begin{tabular*}{\linewidth}{@{\extracolsep{\fill}}cll@{}}
    \toprule
    \textbf{Type} & \textbf{Category} & \textbf{Description} \\
    \midrule
    \multirow{5}{*}{\makecell{\textbf{Sources}}}
      & \textbf{Environment}      & \makecell[l]{Extract user environment information \\ (\eg \texttt{userAgent})}  \\  \Xcline{2-3}{0.05em}
      & \textbf{Behavior}   & \makecell[l]{Record dynamic user activities \\ (\eg \texttt{ScrollX})}\\\Xcline{2-3}{0.05em}
      & \textbf{Storage}      & \makecell[l]{Read/write browser storage data \\ (\eg \texttt{cookie})} \\\Xcline{2-3}{0.05em}
      & \textbf{DOM Access}      & \makecell[l]{Read/write DOM elements \\ (\eg \texttt{appendChild})} \\\Xcline{2-3}{0.05em}
      & \textbf{Aggregation}      & Aggregate user data (\eg \texttt{btoa}) \\ \hline

    \multirow{3}{*}{\makecell{\textbf{Sinks}}}
      & \textbf{Communication}         & \makecell[l]{Communicate between contexts  \\ (\eg \texttt{postMessage})}  \\\Xcline{2-3}{0.05em}
      & \textbf{Navigation}     & Navigate web pages (\eg \texttt{window.open}) \\\Xcline{2-3}{0.05em}
      & \textbf{Network}         & Send data using JS APIs (\eg \texttt{fetch})\\
    \bottomrule
  \end{tabular*}}

      \vspace{-0.4em}
      \captionof{table}{Categories of ATS behaviors.}
  \label{tab:ats_types}
  \end{minipage}%
  \hfill
    \begin{minipage}[b]{0.345\textwidth}
    \centering
    
  \footnotesize
\centering
\renewcommand{\arraystretch}{1.1}
\begin{tabular*}{\linewidth}{r|ccc|c}
\diagbox[width=7.5em, height=2.4em]{\textbf{Source}}{\textbf{Sink}}
    \\ [-5.8em]
    & \rot[50][2em]{\textbf{Communication}}
    & \rot[50][2em]{\textbf{Navigation}}
    & \rot[50][2em]{\textbf{Network}}
    & \textbf{Total}\\  \hline

\textbf{Environment}
    & \cellcolor{red!70}374
    & \cellcolor{red!30}154
    & \cellcolor{red!80}395
    & 923 \\

\textbf{Behavior}
    & \cellcolor{red!15}86
    & \cellcolor{red!30}138
    & \cellcolor{red!55}344
    & 568 \\

\textbf{Storage}
    & \cellcolor{red!5}17
    & \cellcolor{red!0}9
    & \cellcolor{red!10}54
    & 80 \\

\textbf{DOM Access}
    & \cellcolor{red!55}334
    & \cellcolor{red!10}49
    & \cellcolor{red!70}387
    & 770 \\

\textbf{Aggregation}
    & \cellcolor{red!5}21
    & \cellcolor{red!0}8
    & \cellcolor{red!55}338
    & 367 \\ \hline

\textbf{Total}
    & 832
    & 358
    & \textbf{1,518}
\end{tabular*}

    \caption{Heatmap of collaborations among fragmented ATS scripts.}
    \label{tab:heatmap}
  \end{minipage}%
  \hfill
  \begin{minipage}[b]{0.245\textwidth}
    \centering
    \includegraphics[width=\linewidth]{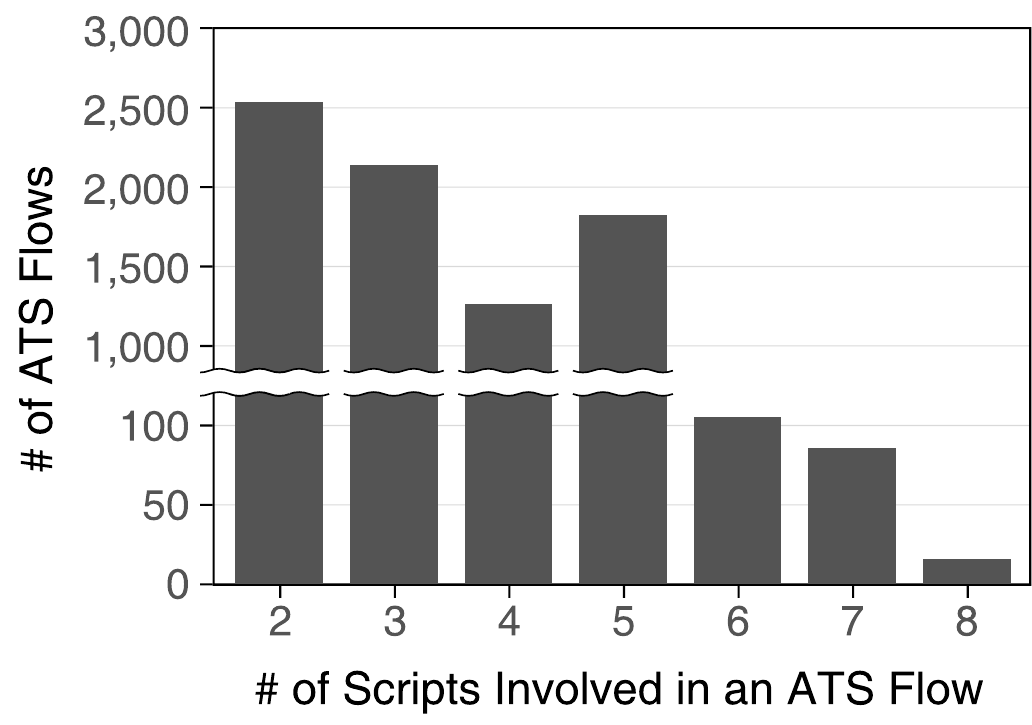}
    \caption{Distribution of the number of scripts involved in each ATS flow.}
    \label{fig:collaboration}
  \end{minipage}
       \vspace{-1em}
\end{figure*}

\subsection{Comparison to Previous Works} \label{ss:comparison}

We compared the detection performance of \sys against three webgraph-based ATS
detection approaches, AdGraph~\cite{iqbal:sp:2020},
WebGraph~\cite{siby:usenixsec:2022}, and AdFlush~\cite{lee:www:2024}.
We also included two JS-based classification methods,
AdCPG~\cite{lee:ccs:2023} and NoT.js~\cite{amjad:ccs:2024}.
We trained AdGraph, WebGraph, AdFlush, and AdCPG on datasets collected from the
Tranco top-10K websites, which \sys also used (\S\ref{ss:setup}).
For NoT.js, only a pre-trained model is available, so we used that model.

Because the baselines classify at different granularities, we mapped each of
them to file-level decisions.
AdGraph, WebGraph, and AdFlush classify network requests rather than JS files,
so we trained their classifiers on the request nodes that fetch JS files and
assigned each prediction to the fetched file.
AdCPG classifies JS files directly, so we trained it on the loaded files.
NoT.js classifies individual functions, so we labeled a file as ATS when any of
its functions was classified as tracking.

We tested all models on the same \allJSTwoK JS files used in
\S\ref{ss:detection}, scoring each tool on the files it can classify.
All tools were evaluated on the same set of scripts, including those triggered
by user interactions, while using their respective graph representations.
Note that our reproduced results for existing tools closely match those
reported in their original papers under the initial loading context, with
accuracy differences of at most 3.05\%. We discuss the reasons for the
remaining discrepancies in \S\ref{s:reproduction}.

Table~\ref{tab:comparison} presents the overall results of the comparison
between \sys and other approaches.
The results clearly show that \sys outperforms the other methods in both
contexts: initial page loading and interaction-triggered loading. Notably, \sys
maintains consistent detection performance across both contexts, achieving an
overall precision of 97.62\%, recall of 95.35\%, and accuracy of 98.96\%.
Other tools perform well only on JS files loaded during the initial page load
(82.45\% recall on average).
However, for JS files triggered by user interactions, their performance drops
substantially (70.57\% recall on average).

Existing tools missed, on average, about 82 ATS scripts that were loaded through
user interactions.
Among these missed scripts, an average of 60 were fragmented scripts
(73.2\%).

\noindent\textbf{Web graph-based approaches.}
AdGraph, WebGraph, and AdFlush failed to capture the complex context of loading
fragmented scripts, leading to an average recall drop of 10.07\%.
In particular, these tools were unable to construct the communication edges
between scripts loaded through user interactions.
As a result, they misclassified \frag that either collect tracking information
or send network requests as non-ATS.

\noindent\textbf{JS-based approaches.}
AdCPG and NoT.js classify individual JS files and functions, respectively.
Since AdCPG trains its model at the granularity of individual files, it fails
to capture inter-file data flows among fragmented scripts, resulting in
a recall drop of 13.14\%.
NoT.js learns the calling context of JS functions only within the initial page
load, making it ineffective at capturing the calling contexts of fragmented
scripts triggered by diverse user interactions. Also, it models function-call
contexts rather than value-level data propagation, limiting its ability to
capture fine-grained tracking flows across scripts.

In summary, existing approaches are not suitably designed to effectively detect
ATS scripts loaded through user interactions.
This limitation is not merely a coverage issue; it is also representational.
Existing graph-based approaches capture relationships among scripts, storage
accesses, and network requests, but do not directly track value-level data
propagation across dynamically loaded scripts. For interaction-triggered
behaviors, such fine-grained data dependencies are instead abstracted into
graph features, obscuring concrete data flows across scripts.

In contrast, \sys combines DTT with interaction simulation to concretely track
such cross-script data flows, enabling the detection of fragmented ATS
behaviors.
This enables \sys to maintain consistently high performance in both the initial
loading context and user interactions.

\subsection{Analysis of ATS Behaviors} \label{ss:fragmented}

We conduct a large-scale analysis to characterize how \frag collaborate and to
quantify the impact of implicit flows on ATS behaviors.
To this end, we ran \sys on the Tranco top-12K websites for a total of four days and identified
\identifiedATS unique ATS scripts, which serve as the basis for the following
analysis.

\noindent{\textbf{Fragmented ATS scripts.}}
Among the \identifiedATS ATS scripts, 665 were fragmented.
Recall that we consider a script within an ATS flow to be fragmented if it
contains at least one source or at least one sink without the corresponding
counterpart.
To examine their fragmentation types, we categorized source and sink behaviors
into eight distinct categories, as outlined in Table~\ref{tab:ats_types}.
We assigned each script to the category of the source or sink it contains
(Category column of Table~\ref{tab:source_list} and Table~\ref{tab:sink_list}).

For each ATS flow involving fragmented scripts, we measured the frequency of
collaborations between fragmented ATS scripts belonging to different
source/sink categories, and summarized the results as a heatmap in
Figure~\ref{tab:heatmap}.
Overall, we observed that \frag frequently collaborate across diverse
source/sink categories.

In particular, scripts containing Network sinks (\eg \texttt{fetch}) frequently
collaborated with other scripts, resulting in 1,518 instances of cross-script
collaboration.
These scripts frequently worked with those containing Environment sources
(\eg \texttt{us\-e\-rAgent}) or DOM Access sources (\eg
\texttt{window.location.href}), directly exfiltrating privacy information.
Collaborations involving Navigation sinks (\eg \texttt{replaceState}) were
less frequent (358 instances). However, they also combined with various source
categories to embed tracking information into URLs.

Figure~\ref{fig:collaboration} shows how many \frag collaborate to perform a
single flow (\ie ATS behavior).
Two to eight \frag worked together across 7,963 flows,
and collaborations of two and three scripts were the most frequent,
appearing in 2,523 and 2,119 flows, respectively.
In the most complex case, eight scripts collaborated across 15 flows to realize
a single tracking behavior.
These findings reveal the complexity of modern advertising and tracking systems
and demonstrate that \sys can effectively detect such collaborative behaviors.

\noindent{\textbf{Implicit flow analysis.}}
We also analyze the involvement of implicit flows in ATS behaviors.
An implicit flow occurs when a taint source does not directly reach a sink, but
still affects whether the sink is reached through a branch
condition~\cite{staicu:2019:plas, king:iciss:2008}.
Since the DTT engine tracks control flow dependencies together with data flows,
it can detect implicit flows~(\S\ref{ss:setup}).
Leveraging this capability, we quantify how much implicit flows contribute to
ATS behaviors.

\begin{figure}[bt]
  \centering
  \input{example/implicit_fingerprinting}
   \vspace{-0.5em}
    \caption{An example of implicit flow-based ATS behavior
    (fingerprinting). The highlighted line shows the sink.}
  \label{fig:implicit_example}
    \vspace{-1em}
\end{figure}

Among the 23,231 ATS flows detected on the 12K websites, 6,211 (26.74\%) relied
on implicit flows to trigger the corresponding ATS behavior. Without
implicit-flow tracking, these behaviors would be difficult to detect.
These flows correspond to 318 of the 1,678 detected ATS scripts (18.95\%).
Prior vulnerability-detection studies have reported limited benefits from
tracking implicit flows~\cite{staicu:2019:plas}.
In contrast, our results show that implicit flows play a substantial role in
privacy-related behaviors, particularly ATS behaviors.

Figure~\ref{fig:implicit_example} shows an example of implicit flow-based ATS
behavior. In Lines \ref{line:fp:plugins}--\ref{line:fp:hover}, the script
encodes browser- and device-specific features into \texttt{sig} by appending
constants based on branch outcomes.  Although the source values do not directly
propagate to \texttt{sig}, they influence it through control-flow dependencies.
Line \ref{line:fp:sink} sends the resulting fingerprint \texttt{sig} through
\texttt{fetch}.
In~\S\ref{ss:implicit_patterns}, we further discuss two dominant implicit-flow
patterns for ATS behaviors and analyze their prevalence.

\subsection{Ablation Study} \label{ss:ablation}

We conducted an ablation study to measure the efficacy of each component: the
interaction list~(\S\ref{ss:phaseone}), the taint
sources~(\S\ref{ss:phasetwo}), and the ATS detection
method~(\S\ref{ss:phasethree}).
Table~\ref{tab:ablation} presents the comparison results between \sys and its
ablated variants.

\begin{table}[bt]
  \centering

  \centering
\newcommand\repfrac{.5}
\newcommand\dashfrac[1]{\renewcommand\repfrac{#1}}
\setlength\replength{8pt}
\newcommand\gogo{.04pt}
\newcommand\tdashfill[1][\repfrac]{\cleaders\hbox to \replength{%
  \smash{\rule[\arraystretch\ht\strutbox]{\repfrac\replength}{\gogo}}}\hfill}
\newcommand\tabdashline{%
  \makebox[0pt][r]{\makebox[\tabcolsep]{\tdashfill\hfil}}%
  \makebox[0pt][l]{\makebox[\columnwidth]{\tdashfill\hfil}}%
  \\[-\arraystretch\dimexpr\ht\strutbox+\dp\strutbox\relax]%
}
\newcommand\tdotfill[1][\repfrac]{\cleaders\hbox to \replength{%
  \smash{\raisebox{\arraystretch\dimexpr\ht\strutbox-.1ex\relax}{.}}}\hfill}
\newcommand\tabdotline{%
  \makebox[0pt][r]{\makebox[\tabcolsep]{\tdotfill\hfil}}\tdotfill\hfil%
  \makebox[0pt][l]{\makebox[\tabcolsep]{\tdotfill\hfil}}%
  \\[-\arraystretch\dimexpr\ht\strutbox+\dp\strutbox\relax]%
}

  \centering
  \setlength{\tabcolsep}{0.15em}{

  \begin{threeparttable}
  \footnotesize
  \renewcommand{\arraystretch}{1.1}
  \begin{tabular*}{\linewidth}{@{\extracolsep{\fill}}lccc@{}}
    \toprule
      \textbf{Approaches} & \textbf{Precision} & \textbf{Recall} & \textbf{Accuracy}  \\
    \midrule
      \textbf{\sys} & \textbf{97.62\%} & \textbf{95.35\%} & \textbf{\adttAcc\%}  \\
\hline
      \textbf{Interaction}: DFS & 74.59\% & 79.53\% & 92.88\%  \\
      \textbf{Interaction}: BFS~\cite{eriksson2021:oakland} & 74.77\% & 90.02\% & 93.96\%  \\
  \textbf{Interaction}: Crawlers used in~\cite{muthu:www:2025,liu:www:2025} & 66.44\% & 85.97\% & 91.40\%  \\
\hline
      \textbf{Sources}: Subset-90\% (317\tnote{$\dagger$}) & 71.88\% & 90.46\% & 93.27\%  \\
      \textbf{Sources}: Subset-80\%  (282\tnote{$\dagger$})& 68.92\% & 85.09\% & 92.02\%  \\
      \textbf{Sources}: Superset-150\% (528\tnote{$\dagger$}) & 76.01\% & 86.92\% & 93.93\%  \\
      \textbf{Sources}: Superset-200\% (704\tnote{$\dagger$}) & 73.88\% & 86.51\% & 93.40\%  \\
      \textbf{Sources}: FP-Tracer (62\tnote{$\dagger$}) & 89.19\% & 45.26\% & 90.98\%  \\
\tabdashline
      \textbf{Sources}: Information Gain (267\tnote{$\dagger$}) & 69.63\% & 85.09\% & 92.21\%  \\
      \textbf{Sources}: TF-IDF (346\tnote{$\dagger$}) & 67.73\% & 83.37\% & 91.56\%  \\
\tabdashline
      \textbf{Sources}: RF-MDI (266\tnote{$\dagger$}) & 83.84\% & 89.22\% & 95.81\%  \\
\hline
      \textbf{Detection}: Logistic Regression & 81.78\% & 61.65\% & 92.20\%  \\
      \textbf{Detection}: Random Forest & 82.59\% & 62.41\% & 92.40\%  \\
    \bottomrule
  \end{tabular*}
  \begin{tablenotes}
      \item[$\dagger$] \# of source APIs.
  \end{tablenotes}
  \end{threeparttable}}

   \vspace{-0.3em}
  \caption{Results for \sys's ablated variants.}
  \label{tab:ablation}
   \vspace{-0.9em}
\end{table}

\noindent{\textbf{User interactions.}}
We compared our interaction scheduler with the depth-first search
(DFS) and breadth-first search (BFS) methods, which explore all possible
combinations of user interactions~\cite{eriksson2021:oakland}.
We also compared \sys with prior interaction-aware
crawlers~\cite{muthu:www:2025,liu:www:2025}, which manually select a subset of
interaction types, such as click and mouse movement.
We ran all ablation variants under the same timeout conditions.
As shown in Table~\ref{tab:ablation}, the interaction-scheduling variants
achieve an average accuracy of 92.75\%. They fall short of \sys's interaction
scheduling mechanism.

\begin{figure}[bt]
  \centering
  \includegraphics[width=\linewidth]{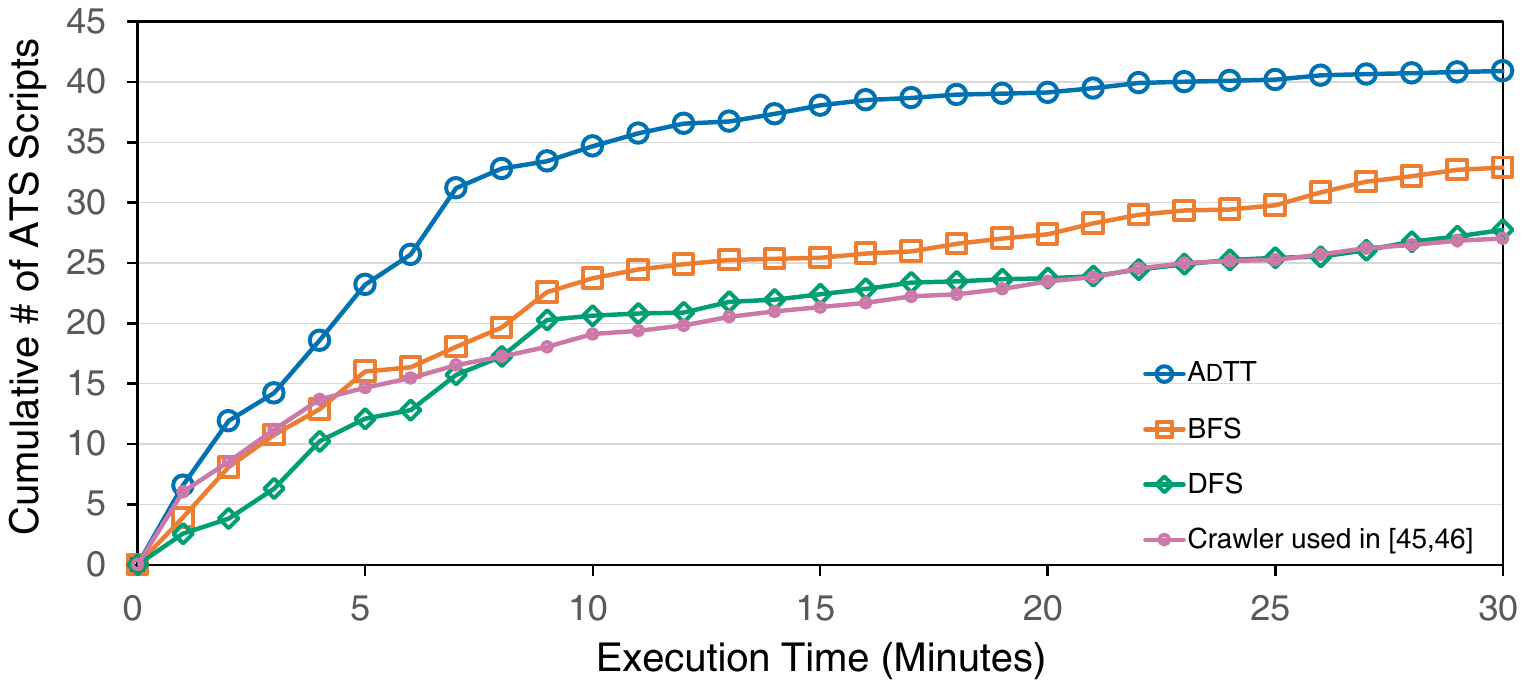}
    \vspace{-1.5em}
  \caption{The average cumulative number of ATS scripts detected by \sys and
    ablation variants over time on a single page.}
  \label{fig:cdf_comp}
   \vspace{-0.7em}
\end{figure}

Figure~\ref{fig:cdf_comp} illustrates the average cumulative number of ATS
scripts discovered per execution time on a single page for \sys, DFS, BFS, and
crawlers used in~\cite{muthu:www:2025,liu:www:2025}.
For identifying 30 ATS scripts, \sys required only 7 minutes,
whereas the ablation variants required at least 26 minutes. Within a 30-minute
timeout, the ablation variants detected only 71\% (on average) of the ATS
scripts found by \sys.

These results show that unguided interaction simulation, as used in prior work,
is ineffective at finding ATS scripts within a fixed timeout. In contrast, our
prioritized interaction list enables efficient ATS detection, demonstrating the
efficacy of our interaction scheduling guided by JS loading
ratios~(\S\ref{ss:phaseone}).

\noindent{\textbf{Taint sources.}}
We compared \sys's taint source set with various source variants. In
particular, we constructed Subset-90\% and Subset-80\% by retaining 90\% and
80\% of \sys's original sources, respectively.
We also constructed Superset-150\% and Superset-200\% by augmenting \sys's
\ourSource sources with additional APIs ranked in descending order of
importance scores, reaching 150\% and 200\% of the original sources,
respectively.
Each subset was randomly sampled five times, and the average performance was
calculated.

As shown in Table~\ref{tab:ablation}, \sys outperforms all other source sets.
It achieves 5.69\% higher accuracy than Subset-90\%, indicating that most APIs
in our source set contribute to its detection performance.
Superset-150\% achieves an accuracy of 93.93\% and Superset-200\% achieves
93.40\%, both lower than \sys. This result suggests that adding more APIs
introduces noise without providing meaningful performance gains.
Moreover, a larger source set substantially increases the overhead of DTT with
interaction simulation, making the analysis much less scalable.

We also compared \sys against the 62 sources used by
FP-Tracer~\cite{boussaha:popets:2024}, which is designed to detect browser
fingerprinting.
FP-Tracer achieves a recall of only 45.26\% because it focuses solely on
browser fingerprinting, which represents a narrow subset of ATS behaviors.

We also prepared statistical variants (\eg information gain~\cite{kent:1983}
and TF-IDF~\cite{aizawa:2003}) that leverage the flow datasets used in the
\phasetwo to estimate, in a data-driven manner, the likelihood that a given API
is involved in ATS behaviors and derive source sets
accordingly.
We observed that these statistical variants achieve an average accuracy of
91.89\%. This result indicates that ATS-related APIs and their combinations
exhibit non-linear relationships and form a complex search space, making it
difficult for conventional statistical methods to derive an optimal source set.

Finally, we compared our TreeSHAP-based source identification method with Mean
Decrease Impurity (MDI)~\cite{breiman:2001}, an alternative approach for
computing feature importance scores in our RF model.
The MDI-based source set (RF-MDI in Table~\ref{tab:ablation}) achieves a recall of 89.22\%
on the 2K websites, resulting in a recall drop of 6.13\% compared to our
source set.
This is because MDI rewards APIs that help separate ATS and
non-ATS flows, even when those APIs are not ATS-related,
which does not match our goal.

In contrast, our TreeSHAP-based approach quantifies how much each API
contributes to classifying a flow as ATS. Using this feature contribution
analysis, \sys distills \ourSource taint sources from the pool of all APIs, providing
broad yet precise coverage of ATS behaviors.

\noindent{\textbf{ATS detection method.}} \label{ss:valid_flow_score}
Finally, we compare the XGBoost model used in the \phasethree with Logistic
Regression and Random Forest.
All models are trained on the same dataset used in the \phasethree and
evaluated on the 2K websites.
XGBoost achieves the best performance, with an accuracy of \adttAcc\%,
demonstrating its effectiveness in capturing non-linear interactions
among taint-source APIs.

\subsection{Interaction Analysis} \label{ss:interaction}

\noindent\textbf{Event handler coverage.}
To evaluate the effectiveness of our interaction prioritization, we measured
the coverage of triggered event handlers on the 2K evaluation websites. Across these
websites, we observed an average of 71 distinct event elements per page. Within
the 30-minute timeout, \sys executed an average of 191.2 interaction sequences
per page and triggered 96.6\% of all event handlers.
Notably, our prioritized list of 20 interaction sequences
(Table~\ref{tab:interaction_statistics}) covers 91.3\% of all event handlers.
In contrast, without applying user interactions, only 4.9\% of all event
handlers were triggered.
These results suggest that the prioritized interaction set guided by JS loading
ratios reduces the interaction search space while providing broad coverage of
dynamically loaded scripts.

\noindent\textbf{Consent banner analysis.}
We analyzed the impact of consent banner clicks on ATS script loading.  To
identify such interactions, we checked whether the interacted element matched a
consent management platform (CMP) selector (\eg OneTrust) or contained
consent-related keywords (\eg GDPR)~\cite{gdpr}.
Among the 1,799 accessible websites, 812 displayed a consent banner. On these websites,
accepting the consent banner loaded 3.17 ATS scripts on average, significantly
more than the 1.26 average on banner-free sites. This observation is consistent
with prior findings that clicking ``Accept'' commonly triggers
additional tracking scripts~\cite{bollinger:usenixsec:2022,bouhoula:usenixsec:2024}.

This result also corroborates our interaction scheduling, as the \texttt{click}
event ranks highest in JS loading ratio (Table~\ref{tab:interaction_statistics}). Notably, even after
excluding consent-triggered ATS scripts, \sys still detected 2.42$\times$ more
ATS scripts than those observed during the initial loading phase. These results
suggest that consent banner interactions contribute substantially to ATS script
loading, but do not fully account for \sys's advantage.

\subsection{Large-scale ATS Script Detection} \label{ss:deployment}

We ran \sys at scale on both the top-12K websites and \emergingWebsites
emerging websites.

\noindent{\textbf{Top-12K websites.}}
As mentioned in \S\ref{ss:fragmented}, we identified \identifiedATS ATS scripts
from 12K websites. Among them, \unknownATS were collectively missed by eight
representative filter
lists~\cite{elist,eprivacy,peterlow,fansocial,warning,uprivacy,adtrack,foy}.

\noindent{\textbf{Emerging websites.}}
We also deployed \sys on emerging websites collected via
CertStream~\cite{certstream} over a 26-day period (\certStreamPeriod).
CertStream continuously provides newly issued TLS certificates, allowing us to
discover emerging websites as they appear.
Over this period, \sys identified a total of \emergingATS ATS scripts from
\emergingWebsites emerging websites, of which \emergingMissed were missed by
the eight filter lists.

In summary, across the top-12K websites and \emergingWebsites emerging
websites, \sys flagged 13,910 scripts as ATS, of which 1,350 were missed by
the eight filter lists.
Two researchers manually reviewed all 1,350 filter-list-missed scripts under
the protocol in \S\ref{s:manual} and discarded 68 as false positives, leaving
\totalMissed confirmed unknown ATS scripts.
We reported the JS URLs of these ATS scripts to filter-list forums to
facilitate list updates.
At the time of writing, maintainers have reviewed \numResponse of these reports
and incorporated \incorporatedATS into the lists.
The remaining \rejectedATS were rejected because of defunct domains or potential
functionality breakage from blocking mixed ATS scripts, rather than
because the scripts were non-ATS.
All other reports are still under review.
These results demonstrate the practical value of \sys for continuous ATS
discovery in the wild and for supporting filter-list maintenance.

\begin{figure}[bt]
  \centering
  \begin{subfigure}[t]{\linewidth}
    \centering
    \input{example/case1_behavior}
    \vspace{-0.5em}
      \caption{\texttt{\textbf{behavioral.js}}.}
    \label{fig:case1_behavior}
  \end{subfigure}

  \vspace{0.6em}

  \begin{subfigure}[t]{\linewidth}
    \centering
    \input{example/case1_form}
     \vspace{-0.5em}
      \caption{\texttt{\textbf{form-tracker.js}}.}
    \label{fig:case1_form}
  \end{subfigure}

  \vspace{0.6em}

  \begin{subfigure}[t]{\linewidth}
    \centering
    \input{example/case1_aggregator}
     \vspace{-0.5em}
      \caption{\texttt{\textbf{aggregator.js}} (loaded upon \texttt{keyup} user interaction).}
    \label{fig:case1_aggregator}
  \end{subfigure}

  \caption{A case study (highlighted lines show the taint sources and a sink).}
  \label{fig:case}
    \vspace{-1.2em}
\end{figure}

\subsection{Case Study} \label{ss:case}

Figure~\ref{fig:case} shows an ATS behavior that operates through the three
fragmented scripts.
We simplified the scripts for clarity of explanation.
\texttt{behavioral.js} (Figure~\ref{fig:case1_behavior}) reads an advertising
identifier from the DOM and stores it in \texttt{adId} (Line 3).
After four seconds, this value is appended to \texttt{window.viewedAdIds} (Line 4).
Meanwhile, \texttt{form\--tracker.js} (Figure~\ref{fig:case1_form}) extracts a
user hash from the URL (Line 3) and stores it in \texttt{window.userMD} (Line 4).
Both scripts are loaded during the initial page load.

Upon a \texttt{keyup} interaction, \texttt{aggregator.js}
(Figure~\ref{fig:case1_aggregator}) is dynamically loaded.
When the user clicks an external link on the page, it appends
\texttt{window.userMD} and \texttt{window.viewedAdIds} as URL parameters
(Line 4) and sends them to a remote server (Line 5).
Through this process, both the user identifier and ad-view information
are transmitted to an external domain.

\sys  identified this collaborative ATS behavior by leveraging \dtt
with two key strategies: (1) treating
\texttt{HTMLMeta\-E\-lem\-e\-n\-t.content} and \texttt{location.search} as
sources, and \texttt{navigat\-o\-r\-.sendBeacon} as a sink; and (2) simulating
the \texttt{keyup} interaction.

\section{Limitations and Discussion} \label{s:discussion}

\noindent\textbf{Deployment.}
As stated in \S\ref{s:design}, \sys targets proactive offline discovery rather
than real-time blocking. By adopting coarser-grained tracking units (\eg at
the function or file level), our approach can be extended to support real-time
blocking~\cite{enck:2010:osdi}.

\noindent\textbf{Robustness.}
\sys is robust to adversarial attacks that manipulate webpage
structures~\cite{zhu:2021:acsac, siby:usenixsec:2022, shin:2024:acsac}, because
we rely on classifying JS rather than relying on its HTML loading context.
Furthermore, because \sys dynamically detects ATS behaviors, it is also
less dependent on static syntax and therefore less susceptible to common
JS obfuscation techniques~\cite{moog:2021:dsn}.

In \S\ref{ss:robustness}, we demonstrate the generality of our methodologies
for interaction scheduling and source identification, by showing their
robustness across diverse website sets.
Even if the interaction ranking or sources change over time as website and ATS
behavior patterns evolve, the prioritized list and taint sources can be
re-derived by re-crawling websites, which took 32 hours for 10K websites in our
setup. This makes them easy to maintain alongside the filter-list update cycle.

\noindent\textbf{Coverage.}
\sys broadens JS execution coverage by simulating user interactions. In our
evaluation, simulating the prioritized interaction sequences achieved 96.6\%
event-handler coverage on the unseen 2K websites (\S\ref{ss:interaction}).
However, because DTT observes only concrete executions,
\sys may still miss certain tracking behaviors triggered by
sophisticated inputs such as URL parameters or form submissions. In our
evaluation, nine of the 18 FNs stemmed from such unreached code paths
(\S\ref{ss:detection}).
Such issues can be mitigated by leveraging state-aware
fuzzing~\cite{guo:2025:ndss} or forced execution~\cite{kim:2017:www} to further
improve coverage.

\noindent\textbf{Bot detection.} Websites that deploy bot detection (\eg
reCAPTCHA and Cloudflare Turnstile) may block or serve degraded content to
crawlers. Trackers may also hide their tracking logic behind such bot
detection.
In our visits to 2K websites, 49 (2.5\%) returned bot-detection responses, such
as CAPTCHA challenges or HTTP 403 responses from bot-management services.
Since every tool is evaluated on the same crawls, such gating applies equally
to the baselines and does not bias our comparison.

\noindent\textbf{Mixed scripts.}
\sys focuses on detecting ATS behaviors at the JS level and does not explicitly
reason about mixed scripts, \ie scripts that combine both benign
functionality and ATS-related behavior within the same
file~\cite{shuang:ndss:2025, amjad:ccs:2024, nikkhah:ccs:2025}.
As a result, this work does not analyze the potential website breakage
that may arise when blocking such mixed scripts.
Our dynamic taint tracking can be extended to identify them by refining
the taint-source set and analyzing flows at a finer granularity,
which we leave for future work.

\section{Related Work}

\noindent\textbf{ATS blocking.}
Prior work has largely focused on augmenting filter lists~\cite{bhagavatula:aisec:2014, gugelmann:popets:2015,
le:2023:usenixsec}.
Gugelmann~\etal~\cite{gugelmann:popets:2015} proposed web traffic features to
expand ad-blocker filter lists. Le~\etal~\cite{le:2023:usenixsec} developed
AutoFR, which generates filter lists using reinforcement learning.

Another recent line of research focuses on identifying unknown ATS resources by
leveraging ML-based approaches~\cite{iqbal:sp:2020,
siby:usenixsec:2022, lee:www:2024, lee:ccs:2023, amjad:ccs:2024,
shuang:ndss:2025,yang:2022:oakland}.
Iqbal~\etal~\cite{iqbal:sp:2020} proposed AdGraph, which integrates HTML
loading context into a web graph and leverages this representation for ML-based
classification.
Siby~\etal~\cite{siby:usenixsec:2022} enhanced AdGraph by additionally
capturing storage accesses to detect URL-based evasion.
Lee and Son~\cite{lee:ccs:2023} proposed AdCPG, which represents JS as a Code
Property Graph (CPG) and applies a graph neural network (GNN) for classification.
Amjad~\etal~\cite{amjad:ccs:2024} proposed NoT.js, which classifies
individual JS functions by leveraging their call stack and calling context.

All of this research has demonstrated the efficacy of identifying ATS resources
collected during the initial page load. However, none of the prior work has
systematically attempted to trigger user interactions to uncover ATS scripts
hidden behind them~\cite{rieder:sp:2026}.
In contrast, \sys identifies \frag concealed within
interactions by leveraging interaction simulation and \dtt.

\noindent\textbf{Dynamic taint tracking.}
There has been a surge in research on applying \dtt in privacy
analysis~\cite{li:ccsac:2021, boussaha:popets:2024, kanyal:2024:www,
    bara:madweb:2026, calzavara:popets:2026}, runtime
monitoring~\cite{sun:2016:ccs, enck:2010:osdi}, and bug
detection~\cite{newsome:2005:ndss, lekies:2013:ccs,
melicher:2018:ndss,melicher:2021:www, she:2020:oakland, klein:2022:esp}.
Sun~\etal~\cite{sun:2016:ccs} proposed a multi-level
information-flow tracking system for the Android runtime.
Several works~\cite{melicher:2018:ndss, lekies:2013:ccs, melicher:2021:www}
applied taint-tracking techniques to detect DOM-based XSS vulnerabilities.
She~\etal~\cite{she:2020:oakland} leveraged neural networks to accelerate taint
tracking.
Calzavara~\etal~\cite{calzavara:popets:2026} compared taint tracking with
syntactic matching for web tracking detection.

Several works have applied DTT to identify browser
fingerprinting~\cite{li:ccsac:2021, boussaha:popets:2024, kanyal:2024:www}.
Li~\etal~\cite{li:ccsac:2021} proposed bytecode-level propagation to trace flows with 72 sources and five sinks.
Boussaha~\etal~\cite{boussaha:popets:2024} classified fingerprinters based on joint entropy classification with 62 sources and 25 sinks.
Unlike these approaches, \sys automatically identifies \ourSource taint sources
that comprehensively capture ATS behaviors. Furthermore, \sys broadens JS
execution coverage by simulating prioritized user interactions.

\section{Conclusion} \label{s:conclusion}

We present \sys, the first approach that combines \dtt with user interactions
for ATS classification.
\sys addresses the technical challenges of minimizing search space over user
interactions and taint sources.
To this end, we propose novel data-driven methodologies for interaction
scheduling and taint source identification.
On the 2K websites, \sys achieves an accuracy of \adttAcc\%, outperforming
the state-of-the-art ATS detection tools.
Our analysis shows that \fragmentedInteractionRate\% of interaction-triggered
ATS scripts are \frag that collaborate with other scripts,
    highlighting a strong association between user interactions and script
    fragmentation. In a large-scale run over the top-12K websites and
    \emergingWebsites emerging websites, \sys uncovers at least \totalATS ATS
    scripts, including \totalMissed scripts missed by existing filter lists.

\clearpage

\section*{Ethics Considerations}\label{s:ethical}

\sys uncovers ATS behavior in production websites through automated
interaction-driven browsing and dynamic taint tracking.  Throughout the design,
    implementation, evaluation, and real-world experiments of \sys, we reviewed
    the ethical implications of our work against the Menlo Report and implemented
    the mitigations described below.

\noindent\textbf{Stakeholders.}
We identify five groups of stakeholders affected by this work:
(1) web users, whose privacy is the primary concern of ATS
measurement and who benefit from improved transparency over how their
client-side data is collected;
(2) website operators of the Tranco top-12K and emerging sites identified
during our one-month crawl, whose servers temporarily handle
additional requests and whose deployed scripts are characterized in our analysis;
(3) advertising and tracking service providers, whose data-collection
practices, including previously unobserved implicit-flow patterns, are
exposed by our system;
(4) browser vendors, privacy-tool developers, and filter-list maintainers,
who can leverage our taint sources, sinks, and labeled flows to strengthen
anti-tracking defenses; and
(5) the broader research community, whose members can use the released artifacts
to study ATS prevalence, evaluate compliance with privacy
regulations (\eg    GDPR, CCPA), and inform future policy.

\noindent\textbf{Impacts (harms) and mitigations.}
We considered the following potential harms and addressed them as follows:
(1) Service disruption.
Automated crawling can introduce non-trivial server load. To minimize this
impact, we honored each site's \texttt{robots.txt} directives, rate-limited
our requests well below typical user browsing rates, capped each site visit at
30~minutes, and ran a single crawler instance per origin.
(2) User-identifiable data.
We never logged into any service, did not submit personal information, did not
crawl pages behind authentication, and disabled persistent identifiers
(cookies, local storage) across sites except where required to reproduce a
specific tracking pattern.
(3) Reputational risk to operators and ATS vendors.
We address two distinct ethical concerns regarding our results.
First, to ensure fair characterization and prevent mislabeling benign
scripts, we validate our results through a two-reviewer manual
labeling protocol (\S\ref{s:manual}).
Second, to minimize the review burden on the community, we aimed
to report only previously unknown ATS scripts to filter-list maintainers.
The only exception stemmed from a bug outside our pipeline: the
\texttt{adblockparser} library~\cite{parser}, which is also used in prior
studies~\cite{siby:usenixsec:2022, lee:ccs:2023, amjad:ccs:2024,
shuang:ndss:2025}, incorrectly classified 114 already-covered scripts as
unknown, causing them to be reported.
Upon discovering this library defect, we promptly withdrew the reports and
disclosed the bug to the library's maintainers.
(4) Dual-use of artifacts.
We acknowledge that ATS vendors could inspect our taint sources
and detection rules to design evasive trackers. To mitigate this issue,
we will share our findings with the community and major ATS-blocking
list maintainers (\eg EasyPrivacy, AdGuard) regarding previously undocumented
implicit-flow tracking patterns and the interaction-gated flows we identified.

\bibliographystyle{IEEEtran}
\bibliography{references}

\appendices

\section{Open Science}\label{s:open}
The artifacts of \sys are available through the following anonymous
repository: \anonymousLink.

\noindent\textbf{Artifact contents and reproduction.}
The repository bundles the code, data, and instructions necessary to validate
the claims of this paper. Specifically, it consists of:
(1)~\sys's source code, comprising the instrumented browser for taint tracking,
the interaction scheduler, the interaction-driven crawler, the Random Forest
source-identification module, and the XGBoost ATS classifier;
(2)~the prioritized interaction list and the \ourSource taint sources together
with their TreeSHAP importance scores;
(3)~the flow-level dataset and crawl traces collected from the Tranco top-12K
websites, including ATS/non-ATS labels used for training and evaluation;
(4)~analysis scripts that reproduce the 5-fold cross-validation, threshold
selection, generality analysis, and the comparison against prior SOTAs; and
(5)~a README that documents the build environment, dependency versions, and
step-by-step commands for reproducing the experiments in the paper.

\section{TreeSHAP Details} \label{ss:treeshap}
SHAP (SHapley Additive exPlanations) is a unified framework for interpreting
the output of machine learning models by attributing a contribution value
to each feature based on cooperative game theory.
Given a model $f(\mathbf{x})$ with feature set $F = \{1, \ldots, M\}$,
the SHAP value $\phi_i$ for feature $i$ is defined as:

\begin{equation}
    \footnotesize
\phi_i =
\sum_{S \subseteq F \setminus \{i\}}
\frac{|S|! (M - |S| - 1)!}{M!}
\left[
f(S \cup \{i\}) - f(S)
\right],
\end{equation}

where $S$ denotes a subset of features excluding $i$, and $f(S)$ represents
the model output when only the features in $S$ are present. This formulation
guarantees several desirable properties, including local accuracy, consistency,
and missingness (features not present contribute zero).

However, the exact computation of SHAP values requires evaluating all
possible feature subsets, resulting in exponential complexity with respect to
the number of features, which is infeasible for practical models.

TreeSHAP~\cite{lundberg:2020} addresses this limitation by exploiting the
internal structure of tree-based models such as Random Forests and XGBoost.
Instead of enumerating all $2^M$ feature subsets, TreeSHAP traces every
root-to-leaf path in each tree and accumulates each feature's marginal
contribution along the path, yielding exact SHAP values in
$O(TLD^{2})$ time, where $T$ is the number of trees, $L$ is the maximum
number of leaves per tree, and $D$ is the maximum depth.

In our work~(\S\ref{ss:phasetwo}), we train a Random Forest classifier to
distinguish ATS flows from non-ATS flows and then apply TreeSHAP to
quantify each source API's contribution to ATS classification.
APIs are selected as taint sources only if their TreeSHAP values
are positive, ensuring they positively contribute to ATS detection.

\section{Generality Analysis} \label{ss:robustness}

We analyze the generality of our interaction scheduling guided by JS loading
ratios (\S\ref{ss:phaseone}) and source identification based on RF feature
importance scores (\S\ref{ss:phasetwo}).
In particular, we perform 5-fold cross-validation on top-10K websites to show
that the prioritized interaction lists, taint source sets, and their
corresponding detection results remain consistent across folds.

\noindent{\textbf{Generality of the interaction scheduling.}} \label{ss:valid_interaction}
Using the \allSequencesTenK interaction sequences obtained from the top-10K
websites~(\S\ref{ss:phaseone}), we performed stratified 5-fold
cross-validation. For each fold, we generated one prioritized list from 80\% of the
sequences and another from the remaining 20\%, and then measured their Jaccard
similarity (\ie top-K similarity) across folds.

\begin{figure}[bt]
    \centering
    \includegraphics[width=\linewidth]{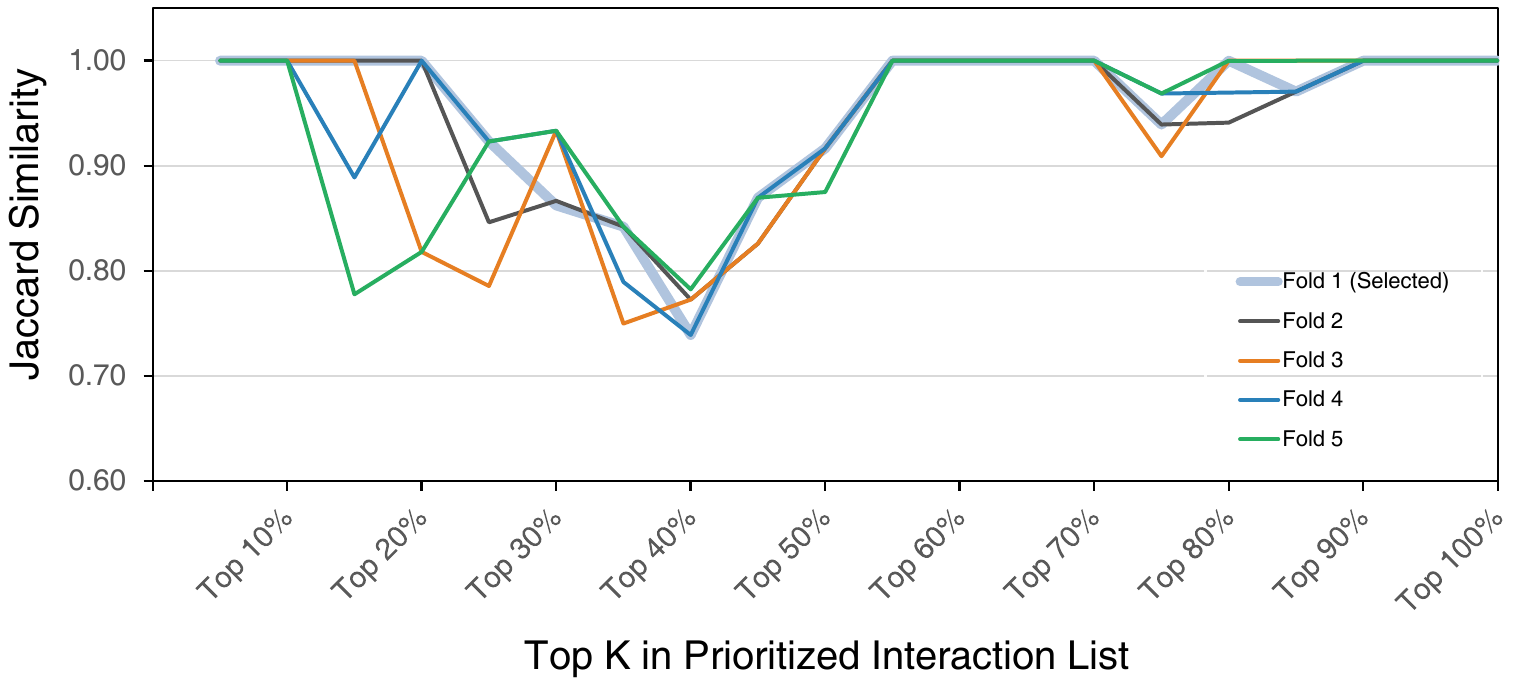}
    \caption{Jaccard similarity of prioritized interaction lists across five folds.}
    \label{fig:interaction_validation_similarity}
\end{figure}

As shown in Figure~\ref{fig:interaction_validation_similarity}, the interaction
sequences within the top 10\% of each fold are identical across folds (Top 10
in Table~\ref{tab:interaction_statistics}).
While variations in interaction priorities appear in the 20--40\% range, the
prioritized lists become stable beyond the top 50\%, demonstrating their
generality and resilience to ranking fluctuations.
\sys uses the prioritized interaction list from Fold
5~(Table~\ref{tab:full_interaction_statistics}), which achieved the best
performance across multiple top-K indices.

\noindent{\textbf{Generality of the source identification.}} \label{ss:valid_source}
To ensure the reliability and generalizability of our TreeSHAP-based source
identification method, we performed 5-fold cross-validation on the
\allFlowsTenK flow dataset collected by the \phasetwo (\S\ref{ss:phasetwo}).
For each fold, we trained the RF model on 80\% of the flows and evaluated it on
the remaining 20\% to measure how well it separates ATS and non-ATS flows.
We also examined how similar the source APIs derived from different folds are
to each other.

As shown in Table~\ref{tab:source_validation}, the source sets derived from
different folds achieve consistently high performance (all above 92\% accuracy),
indicating that RF-based classification is robust in separating ATS
flows from non-ATS flows.
Notably, the source sets derived from different folds are identical, except for
Fold 1, where \texttt{IDBRequest.result} is removed and
\texttt{IntersectionObserverEntry.}\allowbreak\texttt{boundingClientRect} is added.

\begin{table}[bt]
  \centering
  \setlength{\tabcolsep}{0.1em}{
  \footnotesize
  \renewcommand{\arraystretch}{1.1}
  \begin{tabular*}{\linewidth}{@{\extracolsep{\fill}}lcccc@{}}
    \toprule
    \textbf{Folds} & \textbf{Precision} & \textbf{Recall} & \textbf{Accuracy} & \textbf{\# of Taint Sources}\\
    \midrule
      \textbf{Fold 1} & 97.46\% & 93.86\% & 93.22\% & 352 \\
      \textbf{Fold 2} & 97.77\% & 93.39\% & 93.10\% & \textbf{352} \\
      \textbf{Fold 3} & 97.51\% & 93.07\% & 92.65\% & \textbf{352} \\
      \textbf{Fold 4} & 97.41\% & \textbf{94.14\%} & 93.40\% & \textbf{352} \\
      \textbf{Fold 5 (selected)} & \textbf{97.98\%} & 93.81\% & \textbf{93.59\%} & \textbf{352} \\
    \bottomrule
  \end{tabular*}}
  \caption{Generality analysis of source identification based on 5-fold
    cross-validation of the RF model. The 352 sources from Folds 2--5 are
    identical.}
  \label{tab:source_validation}
\end{table}

\section{Interaction Length Analysis} \label{s:depth}

\begin{figure}[bt]
    \centering
    \includegraphics[width=\linewidth]{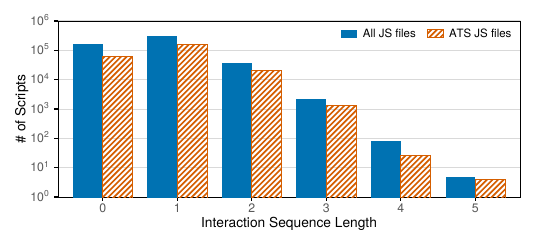}
    \caption{Number of JS files and ATS scripts loaded at each interaction
      sequence length.}
    \label{fig:depth_yield}
\end{figure}

We cap the interaction sequence length at five because the marginal
yield collapses before that bound.
As shown in Figure~\ref{fig:depth_yield}, sequences of length 1 load 299,284 JS
files, whereas those of length 4 and 5 load only 83 and 5 files,
respectively---together accounting for just 0.02\% of all 503,187 loaded JS
files and 0.01\% of the loaded ATS scripts.
Since both quantities decay by about an order of magnitude per additional
length, while sequences of length 4 and 5 already occupy 1.13\% of the
\allSequencesTenK sequences we simulate, exploring length 6 and beyond would spend crawl
time that higher-ranked sequences use more productively.

\section{Threshold Analysis} \label{s:threshold}

\noindent\textbf{Detection threshold in XGBoost.} \label{s:threshold_validation}
The detection threshold (\S\ref{ss:phasethree}) of \sys was determined on the
ROC curve. The optimal threshold was selected at the operating point
that best balances the true positive and false positive rates during training.

\begin{figure}[bt]
    \centering
    \includegraphics[width=\linewidth]{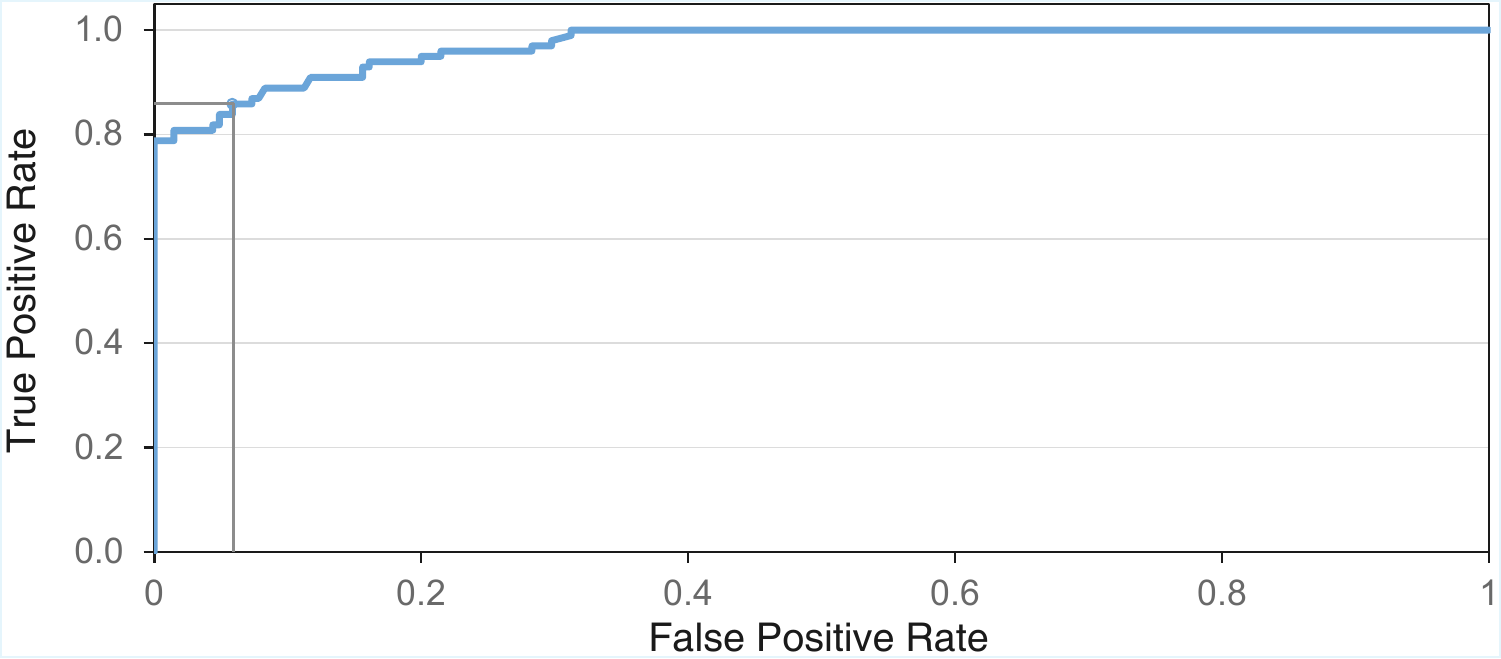}
    \caption{ROC curve across different detection thresholds.}
    \label{fig:roc}
\end{figure}

Figure~\ref{fig:roc} illustrates the ROC curve, showing the relationship
between the true positive rate (TPR) and the false positive rate (FPR) across
different threshold values.
The threshold was chosen as $\theta$ = \threshold at the operating
point (FPR=0.059, TPR=0.859), providing both effective and stable
performance in ATS detection.
Furthermore, the selected threshold point is explicitly marked on the ROC curve
to ensure experimental reproducibility and to clearly justify the decision
criterion for threshold selection.

\begin{figure}[bt]
    \centering
    \includegraphics[width=\linewidth]{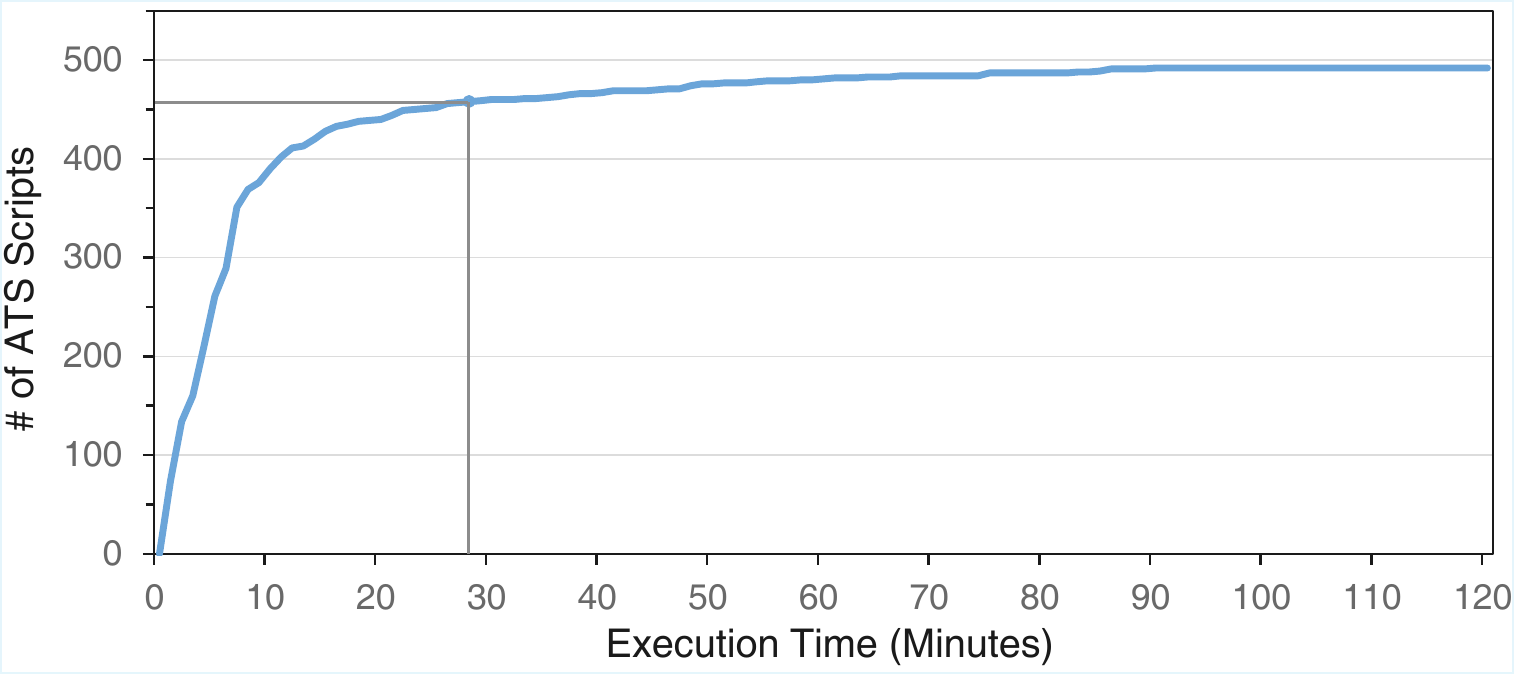}
    \caption{CDF of detection time (up to two hours).}
    \label{fig:timeout}
\end{figure}

\noindent\textbf{Timeout threshold analysis.} \label{ss:timeout_validation}
To evaluate the impact of execution time on ATS detection performance,
we analyzed the number of ATS detections under long crawl time limits.
Figure~\ref{fig:timeout} presents the CDF of ATS detections obtained from data collected over a maximum duration of two hours.
The results show that approximately 90\% of all ATS scripts were detected within the first 27 minutes.
Based on this observation, we set the crawling timeout to 30 minutes.
This analysis demonstrates that \sys can efficiently utilize computational resources without compromising detection performance.

\section{Manual Analysis Protocol} \label{s:manual}

Overall, we conservatively judged a script to be an actual ATS script only when
there was clear evidence of ATS behavior, based on criteria
established in prior work~\cite{iqbal:sp:2020, snyder:2020:pomacs,
iqbal:imc:2017, le:2023:usenixsec, enck:2010:osdi, chen:2021:oakland}.

Specifically, for each possible execution flow, the researchers
examined:
(i)~whether the combination of source APIs corresponds to clearly ATS or
non-ATS usage patterns~\cite{iqbal:sp:2020};
(ii)~whether ATS-related keywords (\eg ``marketing'', ``ad'', ``bot'',
``monitoring'', ``cookie consent'') appear in identifiers, string literals, or
URLs~\cite{snyder:2020:pomacs, iqbal:imc:2017};
(iii)~whether the destination domain is associated with advertising or
analytics services (\eg \url{doubleclick.net},
\url{matomo.org})~\cite{le:2023:usenixsec, enck:2010:osdi, chen:2021:oakland};
and
(iv)~whether the collected data is used for data exfiltration rather than
functional purposes (\eg responsive layout)~\cite{li:ccsac:2021}.
We labeled a script as ATS when a flow it participated in met these
criteria, so a script that contributes only a source or only a sink to a
confirmed ATS flow is labeled ATS as well.
After completing the review, the two researchers cross-checked their labels.
The 11 scripts on which they disagreed were conservatively labeled as non-ATS.
These discrepancies were caused by scripts that collect user data but appear to
be for purposes other than tracking (e.g., bot detection, consent management,
or analytics), and scripts that leak user information but lack IDs to identify
users.

\section{Implicit Flow Patterns} \label{ss:implicit_patterns}

We categorize the two major implicit flow patterns identified in our study: (1)
feature-dependent fingerprinting and (2) navigation-based conditional tracking.
Both patterns facilitate information leakage through \emph{control-flow
dependencies} rather than direct data movement (explicit flow), posing
significant challenges for conventional explicit taint tracking methods.

To derive these two patterns, we manually inspected the 318 ATS scripts whose
detection required implicit-flow tracking (\S\ref{ss:fragmented}).
For each script, we examined the branch conditions reading taint sources and
the sink-reaching string literals produced within those branches.
The following two patterns emerged that together account for 98.8\% of all
implicit ATS flows; the remainder (\eg bot detection via timing, activity-state
heartbeat signaling) consists of long-tail behaviors observed in fewer than 1\%
of flows each.

\begin{figure}[bt]
  \centering
  \input{example/implicit_navigation}
  \caption{An example of implicit flow-based ATS behavior
    (navigation-based conditional tracking). The highlighted line shows the sink.}
  \label{fig:implicit_navigation}
\end{figure}

\noindent\textbf{Feature-dependent fingerprinting (75.5\%).}
In this pattern, a script probes for the presence of specific browser APIs
and encodes each outcome as a single literal character, accumulating them
into a compact categorical signature.
As shown in Figure~\ref{fig:implicit_example}, the results of conditional
branches at Lines \ref{line:fp:plugins}--\ref{line:fp:hover}
determine which character is appended to the signature.
However, the source values themselves are never written into the variable.
While explicit taint tracking can monitor values directly retrieved from an
API (\eg \texttt{navigator.maxTouchPoints}), it fails to capture string
literals (\eg "ptc\_h") assigned within the resulting branches.
These literals depend on the taint source solely through \emph{control-flow
decisions} rather than direct data assignment.
The danger of this pattern lies in its entropy preservation:
even a 5-bit categorical signature partitions devices into 32 classes.
When combined server-side with IP and User-Agent, this method enables stable
cross-session identification without accessing cookies or local storage.
In one case, trackers aggregate over 75 distinct feature probes into a single
leak point, with nearly all data points constructed via implicit flows.

\noindent\textbf{Navigation-based conditional tracking (23.3\%).}
This pattern inspects the page state to trigger URL rewriting via
\texttt{history.replace\-State}.
As shown in Figure~\ref{fig:implicit_navigation}, the script checks the
current path against specific funnel stages (\eg "cart", "product") and
assigns a corresponding label to the URL.
The raw path value is never directly copied; instead, the new URL is
constructed using string literals based on \emph{control-flow decisions}.
This creates two privacy risks.
First, \texttt{replaceState} modifies the address bar without a page reload,
leaving users unaware of the change.
Second, this rewritten URL is automatically leaked to third parties via
the \texttt{Referer} header during the next navigation.
Since no tainted bytes from the source reach the \texttt{replaceState} sink,
this tracking mechanism remains invisible to explicit-only tracking systems.

\section{Baseline Reproduction} \label{s:reproduction}

To confirm that our comparison is fair, Table~\ref{tab:reproduction}
compares each baseline's originally reported performance with our reproduction
in the initial loading context (Table~\ref{tab:comparison}),
which is the setting in which these tools were originally evaluated.
Since the reproduced accuracy stays within 3.05\% of the reported value,
our retraining does not weaken the baselines.

Three factors explain the precision and recall gap.
First, we evaluate every tool only on JS files, whereas
AdGraph~\cite{iqbal:sp:2020} and WebGraph~\cite{siby:usenixsec:2022} report
performance over all resource types (\eg images), which can often be
classified more easily based on request URLs alone.
Second, prior work reports performance using filter-list-based labels, which is
incomplete for previously unknown ATS scripts, whereas we use manually
validated labels; thus, the reported results may differ due to the different
ground-truth construction methods.
Third, features that were selected when these tools were published have since
lost value, as trackers now relocate into first-party contexts through CNAME
aliases and first-party cookies to evade host-based
blocking~\cite{dimova:popets:2021, munir:ccs:2023}, which erodes the URL
features that AdGraph and AdFlush rely on.
Under user interactions, these tools lose a further 8.52 to 16.01\% of recall
(Table~\ref{tab:comparison}), which is the gap our work targets rather than a
reproduction artifact.

\begin{table}[bt]
  \centering
  \setlength{\tabcolsep}{0.3em}
  \footnotesize
  \renewcommand{\arraystretch}{1.1}
  \begin{tabular*}{\linewidth}{@{\extracolsep{\fill}}lcccccc@{}}
    \toprule
    \multirow{2}{*}{\textbf{Approach}} & \multicolumn{3}{c}{\textbf{Originally reported}} & \multicolumn{3}{c}{\textbf{Reproduced}} \\
    \cmidrule(lr){2-4} \cmidrule(lr){5-7}
    & \textbf{Precision} & \textbf{Recall} & \textbf{Accuracy} & \textbf{Precision} & \textbf{Recall} & \textbf{Accuracy} \\
    \midrule
    AdGraph      & 89.10 & 86.60 & 95.33 & 80.49 & 79.52 & 95.45 \\
    WebGraph     & 92.24 & 94.14 & 94.32 & 83.33 & 85.23 & 96.38 \\
    AdFlush      & 99.00 & 98.00 & 99.00 & 82.89 & 81.82 & 96.01 \\
    AdCPG        & 98.18 & 75.83 & 98.75 & 81.69 & 80.56 & 95.70 \\
    NoT.js       & 94.30 & 98.00 & -     & 86.02 & 85.11 & 96.71 \\
    \bottomrule
  \end{tabular*}
  \caption{Originally reported performance versus our reproduction. Reproduced
    values are the Initial Context columns of Table~\ref{tab:comparison}.
    NoT.js reports a score without accuracy figures.}
  \label{tab:reproduction}
\end{table}

\section{List of Prioritized Interaction Sequences} \label{s:interactions}

Table~\ref{tab:full_interaction_statistics} describes the top 40 prioritized
interaction sequences, ranked in descending order, learned from the top-10K
websites.

\section{List of Taint Sources} \label{s:sources}

Table~\ref{tab:source_list_full} shows the full list of the \ourSource taint
sources.

\begin{table}[bt]
  \centering
  \setlength{\tabcolsep}{0.1em}{
  \scriptsize
  \renewcommand{\arraystretch}{1.2}
  \begin{tabular*}{\linewidth}{@{\extracolsep{\fill}}clrrc@{}}
    \toprule
      \textbf{Rank} & \makecell{\textbf{Interaction}\\\textbf{Sequence}} & \makecell{\textbf{Total \# of}\\\textbf{Occurrences}} & \makecell{\textbf{\#\,of\,Occurrences}\\\textbf{Loading\,JS}} & \makecell{\textbf{JS\,Loading}\\\textbf{Ratio}} \\
    \midrule
      1 & \texttt{click} & 49,442 & 45,773 & 92.58\% \\
      2 & \texttt{mousedown} & 3,220 & 2,910 & 90.37\% \\
      3 & \texttt{input} & 827 & 643 & 77.75\% \\
      4 & \texttt{touchstart} & 651 & 461 & 70.81\% \\
      5 & \texttt{dragstart} & 3,101 & 2,116 & 68.24\% \\
      6 & \texttt{submit} & 416 & 279 & 67.07\% \\
      7 & \texttt{scroll} & 398 & 263 & 66.08\% \\
      8 & \texttt{change} & 658 & 423 & 64.29\% \\
      9 & \texttt{mouseout} & 448 & 265 & 59.15\% \\
      10 & \texttt{mouseup} & 447 & 256 & 57.27\% \\
      11 & \texttt{keyup} & 538 & 291 & 54.09\% \\
      12 & \texttt{blur} & 542 & 292 & 53.87\% \\
      13 & \texttt{mouseleave} & 630 & 333 & 52.86\% \\
      14 & \texttt{focus} & 1,330 & 667 & 50.15\% \\
      15 & \texttt{keydown} & 2,155 & 1,031 & 47.84\% \\
      16 & \texttt{mouseenter} & 950 & 444 & 46.74\% \\
      17 & \texttt{focusout} & 151 & 67 & 44.37\% \\
      18 & \texttt{pointerdown} & 401 & 177 & 44.14\% \\
      19 & \texttt{focusin} & 177 & 78 & 44.07\% \\
      20 & \texttt{click$\rightarrow$mousedown} & 329 & 140 & 42.55\% \\
      21 & \texttt{click$\rightarrow$mouseenter} & 160 & 63 & 39.38\% \\
      22 & \texttt{click$\rightarrow$input} & 309 & 121 & 39.16\% \\
      23 & \texttt{mouseover} & 3,398 & 1,323 & 38.93\% \\
      24 & \texttt{change$\rightarrow$click} & 180 & 69 & 38.33\% \\
      25 & \texttt{click$\rightarrow$click} & 14,611 & 4,911 & 33.61\% \\
      26 & \texttt{mousemove} & 257 & 85 & 33.07\% \\
      27 & \texttt{click$\rightarrow$mouseover} & 669 & 160 & 23.92\% \\
      28 & \texttt{click$\rightarrow$mousemove} & 151 & 35 & 23.18\% \\
      29 & \texttt{click$\rightarrow$submit} & 180 & 38 & 21.11\% \\
      30 & \texttt{click$\rightarrow$click$\rightarrow$click} & 975 & 200 & 20.51\% \\
      31 & \texttt{click$\rightarrow$keydown} & 721 & 144 & 19.97\% \\
      32 & \texttt{click$\rightarrow$focus} & 280 & 54 & 19.29\% \\
      33 & \texttt{click$\rightarrow$change} & 334 & 64 & 19.16\% \\
      34 & \texttt{keydown$\rightarrow$click} & 303 & 54 & 17.82\% \\
      35 & \texttt{click$\rightarrow$dragstart} & 198 & 33 & 16.67\% \\
      36 & \texttt{mouseover$\rightarrow$mouseover} & 298 & 49 & 16.44\% \\
      37 & \texttt{input$\rightarrow$click} & 253 & 26 & 10.28\% \\
      38 & \texttt{focus$\rightarrow$click} & 186 & 19 & 10.22\% \\
      39 & \texttt{mouseover$\rightarrow$click} & 341 & 31 & 9.09\% \\
      40 & \makecell[l]{\texttt{click$\rightarrow$click$\rightarrow$}\\\texttt{click$\rightarrow$click}} & 173 & 9 & 5.20\% \\
    \bottomrule
  \end{tabular*}}
    \caption{Prioritized interaction sequences (top 40), ranked in descending order, learned from the top-10K websites.}
  \label{tab:full_interaction_statistics}
\end{table}

\clearpage

\begin{table*}[h]
  \centering
  \setlength{\tabcolsep}{0.1em}{
  \footnotesize
  \renewcommand{\arraystretch}{1.1}
  \resizebox{\textwidth}{!}{%
  \begin{tabular}{ll}
    \toprule
      \textbf{Category} & \textbf{Sources}  \\
    \midrule
      \textbf{Environment}
      & \makecell[l]{\texttt{MessageEvent.origin} / \texttt{Location.ancestorOrigins} / \texttt{URL.origin} / \texttt{Window.location} / \texttt{HTMLDocument.location} / \texttt{Location.pathname}\\
                     \texttt{Window.navigator} / \texttt{Location.href} / \texttt{Navigator.userAgent} / \texttt{Window.window} / \texttt{Window.frames} / \texttt{Window.parent}\\
                     \texttt{Window.top} / \texttt{Location.origin} / \texttt{Location.hostname} / \texttt{URL.href} / \texttt{Window.origin} / \texttt{Window.innerWidth} / \texttt{HTMLAnchorElement.href}\\
                     \texttt{Window.length} / \texttt{Window.self} / \texttt{HTMLAnchorElement.hostname} / \texttt{HTMLAnchorElement.pathname} / \texttt{Window.devicePixelRatio}\\
                     \texttt{Screen.width} / \texttt{Document.URL} / \texttt{Navigator.userAgentData} / \texttt{Location.host} / \texttt{HTMLAnchorElement.protocol} / \texttt{Navigator.languages}\\
                     \texttt{Location.protocol} / \texttt{Screen.height} / \texttt{Document.referrer} / \texttt{HTMLAnchorElement.host} / \texttt{URL.hostname} / \texttt{Window.screen}\\
                     \texttt{Location.toString} / \texttt{URL.protocol} / \texttt{Window.name} / \texttt{URL.pathname} / \texttt{Window.innerHeight} / \texttt{Navigator.maxTouchPoints}\\
                     \texttt{URL.host} / \texttt{Navigator.connection} / \texttt{NetworkInformation.effectiveType} / \texttt{Navigator.language} / \texttt{Document.domain} / \texttt{Screen.colorDepth}\\
                     \texttt{Window.external} / \texttt{PluginArray.length} / \texttt{MimeTypeArray.length} / \texttt{HTMLAnchorElement.origin} / \texttt{Window.matchMedia} / \texttt{Navigator.platform}\\
                     \texttt{Screen.availLeft} / \texttt{Document.characterSet} / \texttt{Document.compatMode} / \texttt{URL.username} / \texttt{NetworkInformation.rtt} / \texttt{NavigatorUAData.brands}\\
                     \texttt{ScreenOrientation.type} / \texttt{Screen.orientation} / \texttt{Screen.availTop} / \texttt{Navigator.deviceMemory} / \texttt{Screen.availWidth} / \texttt{Navigator.plugins}\\
                     \texttt{Screen.pixelDepth} / \texttt{URL.searchParams} / \texttt{ScreenOrientation.angle} / \texttt{Location.search} / \texttt{Document.charset} / \texttt{Navigator.appVersion}\\
                     \texttt{Navigator.mimeTypes} / \texttt{Window.trustedTypes} / \texttt{Window.clientInformation} / \texttt{Navigator.vendor} / \texttt{Screen.availHeight} / \texttt{Document.dir}\\
                     \texttt{PermissionStatus.state} / \texttt{Navigator.hardwareConcurrency} / \texttt{SpeechSynthesis.getVoices} / \texttt{HTMLAnchorElement.hash}\\
                     \texttt{MessageEvent.data} / \texttt{MessageEvent.source} / \texttt{XMLHttpRequest.response} / \texttt{XMLHttpRequest.status} / \texttt{XMLHttpRequest.readyState}\\
                     \texttt{XMLHttpRequest.responseText} / \texttt{XMLHttpRequest.getAllResponseHeaders} / \texttt{Response.status} / \texttt{Response.json} / \texttt{Headers.get}\\
                     \texttt{WebSocket.readyState} / \texttt{ProgressEvent.loaded}\\
                     \texttt{PerformanceResourceTiming.responseStart} / \texttt{PerformanceResourceTiming.transferSize} / \texttt{PerformanceResourceTiming.connectStart}\\
                     \texttt{PerformanceResourceTiming.domainLookupStart} / \texttt{PerformanceResourceTiming.serverTiming} / \texttt{PerformanceResourceTiming.requestStart}\\
                     \texttt{PerformanceResourceTiming.initiatorType} / \texttt{PerformanceResourceTiming.nextHopProtocol} / \texttt{PerformanceResourceTiming.workerStart}\\
                     \texttt{PerformanceResourceTiming.redirectStart} / \texttt{PerformanceResourceTiming.fetchStart} / \texttt{PerformanceResourceTiming.redirectEnd}\\
                     \texttt{PerformanceResourceTiming.domainLookupEnd} / \texttt{PerformanceResourceTiming.connectEnd} / \texttt{PerformanceResourceTiming.responseEnd}\\
                     \texttt{PerformanceResourceTiming.secureConnectionStart} / \texttt{PerformanceResourceTiming.decodedBodySize} / \texttt{PerformanceResourceTiming.encodedBodySize}\\
                     \texttt{PerformanceServerTiming.name} / \texttt{PerformanceServerTiming.duration} / \texttt{PerformanceServerTiming.description}}
      \\\hline
      \textbf{Behavior}
      & \makecell[l]{\texttt{Window.history} / \texttt{Window.setTimeout} / \texttt{Event.target} / \texttt{Window.visualViewport} / \texttt{Window.pageYOffset} / \texttt{Window.event}\\
                     \texttt{Event.currentTarget} / \texttt{Window.pageXOffset} / \texttt{Event.type} / \texttt{Window.scrollY} / \texttt{Document.getAnimations} / \texttt{Document.visibilityState}\\
                     \texttt{Window.requestAnimationFrame} / \texttt{Document.createEvent} / \texttt{Document.scrollingElement} / \texttt{Window.scrollX} / \texttt{Window.setInterval}\\
                     \texttt{Window.requestIdleCallback} / \texttt{HTMLMediaElement.currentTime} / \texttt{Window.screenY} / \texttt{Window.screenX} / \texttt{HTMLMediaElement.volume} / \texttt{History.length}\\
                     \texttt{Window.screenTop} / \texttt{Window.screenLeft} / \texttt{History.state} / \texttt{Event.timeStamp} / \texttt{History.scrollRestoration} / \texttt{VisualViewport.height}\\
                     \texttt{Window.performance} / \texttt{Performance.timing} / \texttt{Performance.now} / \texttt{Performance.memory} / \texttt{Performance.timeOrigin} / \texttt{Performance.navigation}\\
                     \texttt{Performance.measure}\\
                     \texttt{PerformanceTiming.navigationStart} / \texttt{PerformanceTiming.responseStart} / \texttt{PerformanceTiming.redirectEnd} / \texttt{PerformanceTiming.domInteractive}\\
                     \texttt{PerformanceTiming.loadEventEnd} / \texttt{PerformanceTiming.connectStart} / \texttt{PerformanceTiming.loadEventStart}\\
                     \texttt{PerformanceTiming.secureConnectionStart} / \texttt{PerformanceTiming.domComplete} / \texttt{PerformanceTiming.connectEnd} / \texttt{PerformanceTiming.requestStart}\\
                     \texttt{PerformanceTiming.redirectStart} / \texttt{PerformanceTiming.domainLookupEnd} / \texttt{PerformanceTiming.responseEnd} / \texttt{PerformanceTiming.domainLookupStart}\\
                     \texttt{PerformanceNavigationTiming.type} / \texttt{PerformanceNavigationTiming.activationStart} / \texttt{PerformanceNavigationTiming.domInteractive}\\
                     \texttt{PerformanceNavigationTiming.domContentLoadedEventStart} / \texttt{PerformanceNavigationTiming.domComplete}\\
                     \texttt{PerformanceNavigationTiming.domContentLoadedEventEnd} / \texttt{PerformanceNavigationTiming.redirectCount}\\
                     \texttt{PerformanceNavigationTiming.loadEventStart} / \texttt{PerformanceNavigationTiming.loadEventEnd}\\
                     \texttt{PerformanceNavigation.type} / \texttt{PerformanceNavigation.redirectCount} / \texttt{IdleDeadline.timeRemaining} / \texttt{LargestContentfulPaint.loadTime}\\
                     \texttt{LayoutShift.value} / \texttt{ErrorEvent.colno} / \texttt{ErrorEvent.error} / \texttt{ErrorEvent.message} / \texttt{ErrorEvent.filename} / \texttt{ErrorEvent.lineno}\\
                     \texttt{DOMException.message} / \texttt{DOMException.name}}
      \\\hline
      \textbf{Storage}
      & \makecell[l]{\texttt{Document.cookie} / \texttt{Storage.getItem} / \texttt{Window.localStorage} / \texttt{Window.sessionStorage} / \texttt{DOMStringList.length} / \texttt{Storage.length}\\
                     \texttt{Storage.key} / \texttt{IDBRequest.result}}
      \\\hline
      \textbf{DOM Access}
      & \makecell[l]{\texttt{Document.getElementById} / \texttt{Document.createElement} / \texttt{Window.document} / \texttt{Document.currentScript} / \texttt{Node.nodeType} / \texttt{Document.defaultView}\\
                     \texttt{Node.parentNode} / \texttt{Document.documentElement} / \texttt{Document.body} / \texttt{Document.querySelectorAll} / \texttt{Document.title} / \texttt{Element.getAttribute}\\
                     \texttt{Document.createElementNS} / \texttt{NodeList.length} / \texttt{Node.ownerDocument} / \texttt{Node.appendChild} / \texttt{Node.cloneNode} / \texttt{HTMLCollection.length}\\
                     \texttt{HTMLElement.innerText} / \texttt{Document.getElementsByTagName} / \texttt{HTMLIFrameElement.contentWindow} / \texttt{HTMLScriptElement.src}\\
                     \texttt{Document.getElementsByClassName} / \texttt{Document.querySelector} / \texttt{Node.textContent} / \texttt{HTMLElement.dataset}\\
                     \texttt{HTMLTextAreaElement.defaultValue} / \texttt{Element.className} / \texttt{Node.parentElement} / \texttt{NamedNodeMap.getNamedItem}\\
                     \texttt{Document.adoptedStyleSheets} / \texttt{Document.scripts} / \texttt{Element.tagName} / \texttt{Node.firstChild} / \texttt{HTMLLinkElement.href} / \texttt{MutationRecord.addedNodes}\\
                     \texttt{Node.nodeName} / \texttt{Document.readyState} / \texttt{HTMLElement.offsetWidth} / \texttt{HTMLElement.style} / \texttt{Element.innerHTML} / \texttt{HTMLElement.offsetHeight}\\
                     \texttt{Document.head} / \texttt{CSSStyleDeclaration.getPropertyValue} / \texttt{Window.getComputedStyle} / \texttt{Node.insertBefore} / \texttt{HTMLIFrameElement.src}\\
                     \texttt{Node.childNodes} / \texttt{Element.querySelectorAll} / \texttt{Element.getElementsByTagName} / \texttt{Attr.value} / \texttt{Document.createDocumentFragment}\\
                     \texttt{Element.clientWidth} / \texttt{Attr.name} / \texttt{Element.getElementsByClassName} / \texttt{Node.lastChild} / \texttt{NamedNodeMap.length} / \texttt{Node.baseURI}\\
                     \texttt{Document.createTextNode} / \texttt{Element.clientHeight} / \texttt{HTMLInputElement.value} / \texttt{Node.nextSibling} / \texttt{Element.attributes}\\
                     \texttt{HTMLImageElement.currentSrc} / \texttt{Node.compareDocumentPosition} / \texttt{Node.removeChild} / \texttt{Element.namespaceURI} / \texttt{Document.caretRangeFromPoint}\\
                     \texttt{Element.querySelector} / \texttt{Document.createComment} / \texttt{Document.styleSheets} / \texttt{MutationRecord.target} / \texttt{TreeWalker.nextNode} / \texttt{Element.id}\\
                     \texttt{DocumentFragment.querySelector} / \texttt{Document.createTreeWalker} / \texttt{HTMLMetaElement.content} / \texttt{HTMLElement.offsetTop} / \texttt{Element.firstElementChild}\\
                     \texttt{TreeWalker.currentNode} / \texttt{MutationRecord.removedNodes} / \texttt{Node.previousSibling} / \texttt{HTMLElement.offsetParent} / \texttt{HTMLTitleElement.text}\\
                     \texttt{HTMLButtonElement.type} / \texttt{Element.classList} / \texttt{Element.clientLeft} / \texttt{Node.getRootNode} / \texttt{Element.closest} / \texttt{Element.clientTop}\\
                     \texttt{HTMLImageElement.src} / \texttt{StyleSheetList.length} / \texttt{HTMLElement.offsetLeft} / \texttt{HTMLScriptElement.type} / \texttt{CSSStyleDeclaration.cssFloat}\\
                     \texttt{MutationRecord.type} / \texttt{DocumentFragment.querySelectorAll} / \texttt{Node.nodeValue} / \texttt{CSSStyleSheet.insertRule} / \texttt{Node.replaceChild}\\
                     \texttt{Element.getClientRects} / \texttt{Element.outerHTML} / \texttt{HTMLInputElement.type} / \texttt{Document.activeElement} / \texttt{CSSStyleSheet.cssRules}\\
                     \texttt{CSSStyleDeclaration.length} / \texttt{HTMLInputElement.name} / \texttt{HTMLLinkElement.sheet} / \texttt{HTMLCollection.item} / \texttt{Document.importNode}\\
                     \texttt{Element.previousElementSibling} / \texttt{DOMTokenList.length} / \texttt{Document.evaluate} / \texttt{Document.createNSResolver} / \texttt{Element.lastElementChild}\\
                     \texttt{Document.forms} / \texttt{Element.insertAdjacentElement} / \texttt{HTMLCanvasElement.height} / \texttt{HTMLCanvasElement.width}\\
                     \texttt{Element.getBoundingClientRect} / \texttt{DOMRect.height} / \texttt{DOMRect.width} / \texttt{DOMRect.y} / \texttt{DOMRect.x}\\
                     \texttt{DOMRectReadOnly.bottom} / \texttt{DOMRectReadOnly.left} / \texttt{DOMRectReadOnly.right} / \texttt{DOMRectReadOnly.top} / \texttt{DOMRectReadOnly.width} / \texttt{DOMRectReadOnly.y}\\
                     \texttt{IntersectionObserverEntry.intersectionRatio} / \texttt{IntersectionObserverEntry.target} / \texttt{IntersectionObserverEntry.boundingClientRect}\\
                     \texttt{ResizeObserverEntry.target} / \texttt{LargestContentfulPaint.element} / \texttt{LayoutShift.sources}}
      \\\hline
      \textbf{Aggregation}
      & \makecell[l]{\texttt{JSON.stringify} / \texttt{Window.crypto} / \texttt{Crypto.getRandomValues} / \texttt{Window.atob} / \texttt{Window.btoa} / \texttt{Crypto.randomUUID} / \texttt{TextEncoder.encode}\\
                     \texttt{Window.structuredClone} / \texttt{TextDecoder.decode} / \texttt{DOMParser.parseFromString} / \texttt{HTMLCanvasElement.toDataURL}\\
                     \texttt{Performance.getEntriesByType} / \texttt{Performance.getEntriesByName} / \texttt{PerformanceObserverEntryList.getEntries} / \texttt{PerformanceObserver.takeRecords}\\
                     \texttt{PerformanceEntry.startTime} / \texttt{PerformanceEntry.duration} / \texttt{PerformanceEntry.name} / \texttt{PerformanceEntry.entryType}\\
                     \texttt{PerformanceLongTaskTiming.toJSON} / \texttt{Blob.size}}
      \\
    \bottomrule
  \end{tabular}}}
  \caption{Full list of \ourSource sources with their categories.}
  \label{tab:source_list_full}
\end{table*}

\end{document}